\documentclass[]{pasj02} 
\usepackage[switch,mathlines]{lineno} 
\usepackage{natbib} 
\usepackage{url}

\jyear{2026}
\Received{}
\Accepted{}

\graphicspath{{./}{./fig/}} 

\begin{document} 

\title{Bulge assembly and central star formation in massive star-forming galaxies at $z\sim1.5$ with JWST and ALMA}

\author{
Daichi \textsc{Kashino},\altaffilmark{1}\altemailmark\orcid{0000-0001-9044-1747} \email{kashinod.astro@gmail.com}
Tomoko L. \textsc{Suzuki},\altaffilmark{2}\orcid{0000-0002-3560-1346}
John D. \textsc{Silverman},\altaffilmark{2,3,4,5} \orcid{0000-0002-0000-6977}
Boris S. \textsc{Kalita},\altaffilmark{2,6} \orcid{0000-0001-9215-7053}
Annagrazia \textsc{Puglisi},\altaffilmark{7}\orcid{0000-0001-9369-1805}
Emanuele \textsc{Daddi},\altaffilmark{8}\orcid{0000-0002-3331-9590} 
Alvio \textsc{Renzini},\altaffilmark{9}\orcid{0000-0002-7093-7355}
Andreas L. \textsc{Faisst},\altaffilmark{10}\orcid{0000-0002-9382-9832}
Michaela \textsc{Hirschmann},\altaffilmark{11,12}\orcid{0000-0002-3301-3321}
Rion \textsc{Oh},\altaffilmark{13,14}\orcid{0009-0000-7075-5554}
Wuji \textsc{Wang},\altaffilmark{10}\orcid{0000-0002-7964-6749}
Rasha M. \textsc{Samir}\altaffilmark{15}\orcid{0000-0003-2716-8332}
}

\altaffiltext{1}{National Astronomical Observatory of Japan, 2-21-1 Osawa, Mitaka, Tokyo, 181-8588, Japan}
\altaffiltext{2}{Kavli Institute for the Physics and Mathematics of the Universe (Kavli IPMU, WPI), UTIAS, Tokyo Institutes for Advanced Study, University of Tokyo, Chiba, 277-8583, Japan}
\altaffiltext{3}{Center for Data-Driven Discovery, Kavli IPMU (WPI), UTIAS, The University of Tokyo, Kashiwa, Chiba 277-8583, Japan}
\altaffiltext{4}{Department of Astronomy, School of Science, The University of Tokyo, 7-3-1 Hongo, Bunkyo, Tokyo 113-0033, Japan}
\altaffiltext{5}{Center for Astrophysical Sciences, Department of Physics and Astronomy, Johns Hopkins University, Baltimore, MD 21218, USA}
\altaffiltext{6}{Kavli Institute for Astronomy and Astrophysics, Peking University, Beijing 100871, People's Republic of China}
\altaffiltext{7}{School of Physics and Astronomy, University of Southampton, Highfield, SO17 1BJ, UK}
\altaffiltext{8}{CEA, IRFU, DAp, AIM, Universit{\'e} Paris-Saclay, Universit{\'e} Paris Cit{\'e}, Sorbonne Paris Cit{\'e}, CNRS, 91191 Gif-sur-Yvette, France}
\altaffiltext{9}{INAF -- Osservatorio Astronomico di Padova, Vicolo dell'Osservatorio 5, I-35122 Padova, Italy}

\altaffiltext{10}{IPAC, California Institute of Technology, 1200 E. California Blvd. Pasadena, CA 91125, USA}
\altaffiltext{11}{Institute of Physics, GalSpec, Ecole Polytechnique Federale de Lausanne, Observatoire de Sauverny, Chemin Pegasi 51, 1290 Versoix,
Switzerland}
\altaffiltext{12}{INAF, Astronomical Observatory of Trieste, Via Tiepolo 11, 34131 Trieste, Italy}
\altaffiltext{13}{Department of Astronomy, University of Washington, Physics-Astronomy Building, Box 351580, Seattle, WA 98195-1700, USA}
\altaffiltext{14}{Department of Physics, KAIST, Daejeon 34141, Republic of Korea}
\altaffiltext{15}{National Research Institute of Astronomy and Geophysics (NRIAG), 1 El-Marsad Street, Helwan, Cairo 11421, Egypt}


\maketitle

\begin{abstract}
We present a structural analysis of massive ($\log (M_\ast/M_\odot) > 10.6$) star-forming galaxies at $z_{\rm spec}\sim1.5$ in the rest-frame optical and near-infrared using \textit{JWST}/NIRCam imaging from COSMOS-Web. We decompose the F444W images into bulge and disk components and evaluate the physical properties of the central regions (i.e., within 1~kpc) through SED fitting of multi-band photometry from \textit{JWST} and \textit{HST}. The full galaxy sample was observed with the Atacama Large Millimeter/submillimeter Array (ALMA) in Band 7, allowing us to investigate the dust and gas properties in relation to the stellar distribution, particularly the prominence of the bulge. We find that massive star-forming galaxies at $z\sim1.5$ have bulge-to-total ratios (B/T) spanning a wide range from $\sim0.1$ to 0.8.
We find little correlation between B/T and the galaxy-wide specific star formation rate (sSFR), gas fraction, or gas depletion time, suggesting that the build-up of a substantial bulge does not necessarily coincide with a reduced gas reservoir or star-formation efficiency. The ALMA dust emission is generally co-spatial with and comparable in size to the stellar bulges, and the central regions have systematically redder colors than the galaxies as a whole, consistent with ongoing obscured star formation.  Galaxies with more prominent bulges tend to have higher central-to-galaxy-wide sSFR ratios, and the central stellar mass densities remain below those typical of quiescent galaxies at similar redshifts, suggesting that the bulges are still growing in situ rather than being quenched from the inside out.  Furthermore, the relation between SFR and gas mass within the central regions suggests substantial galaxy-to-galaxy variation in the mode of star formation. While some galaxies exhibit short depletion timescales, many have values comparable to the galaxy-wide estimates of around 1~Gyr, suggesting that central star formation does not generally proceed in an extreme starburst mode.
\end{abstract}


\section{Introduction}

Galaxies in the present-day universe exhibit a clear bimodality in their physical properties, particularly in star-formation activity, color, and morphology \citep[e.g.,][]{2001AJ....122.1861S,2004ApJ...600..681B,2004MNRAS.353..713K,2015ApJ...801L..29R}.  At the massive end, star-forming galaxies are predominantly disk-dominated, whereas quiescent galaxies are more often elliptical or bulge-dominated.  This association suggests a close connection between the build-up of central stellar structures and the suppression of star formation, i.e., galaxy quenching \citep[e.g.,][]{2008ApJ...688..770F,2012ApJ...753..167B,2014ApJ...788...11L,2017ApJ...840...47B}.  However, the correspondence observed in the local universe between morphology and star formation activity does not by itself establish their temporal or causal relationship.  It therefore remains unclear when and how central stellar structures are assembled in massive star-forming galaxies and whether their growth is associated with changes in the cold gas reservoir or star formation efficiency.

A key epoch for addressing these questions is $z \sim 1$--3, commonly referred to as ``cosmic noon,'' when the cosmic star formation rate density reaches its peak  \citep[e.g.,][]{2014ARA&A..52..415M}.  A substantial fraction of the stellar mass in present-day galaxies was formed during this period, and the massive quiescent population was being established.  Massive star-forming galaxies at cosmic noon therefore provide an opportunity to investigate the build-up of central stellar structures before and during the transition to quiescence (see \citealt{2020ARA&A..58..661F} for a recent review).
Understanding this process requires measurements of the stellar structure, obscured star formation and gas reservoir within individual galaxies.

The \textit{Hubble Space Telescope} (\textit{HST}) pioneered studies of the internal structure of high-redshift galaxies through its high spatial resolution and wavelength coverage up to $\sim1.6\, \mu$m \citep[e.g.,][]{2011ApJ...742...96W,2014ApJ...788...28V}.  Subsequent studies revealed compact central stellar components in massive star-forming galaxies, suggesting that substantial central mass concentrations were already being assembled at cosmic noon \citep[e.g.,][]{2013ApJ...765..104B,2014ApJ...788...11L,2015ApJ...813...23V}.
However, at $z \gtrsim 1.5$, even the longest-wavelength \textit{HST} imaging probes only the rest-frame optical.  The observed light distribution can therefore be strongly affected by radial variations in dust attenuation and stellar population age, as also suggested by numerical simulations \citep{2019MNRAS.488.1779C,2022MNRAS.510.3321P}.
A more complete view of central structure formation requires observations covering both the rest-frame near-infrared (NIR) and far-infrared (FIR).

The \textit{James Webb Space Telescope} (\textit{JWST}) now enables the rest-frame NIR structures of galaxies to be mapped out to $z\sim 2.5$ with high angular resolution.  Compared with rest-frame ultraviolet or optical light, the rest-frame NIR provides a more direct view of the distribution of the existing stellar population and is less sensitive to spatial variations in recent star formation and dust attenuation.  Recent NIRCam studies have revealed the detailed bulge and disk structures of galaxies around cosmic noon \citep[e.g.,][]{2022ApJ...937L..33S,2022ApJ...939L...7C,2022ApJ...941L..37M,2023A&A...676A..26G,2024A&A...688A..53L,2024ApJ...960...25K,2025MNRAS.537..402K}.  In particular, recent studies further suggest that we are directly witnessing substantial bulge growth in massive galaxies at cosmic noon \citep[e.g.,][]{2024ApJ...968...15L,2024Natur.636...69T,2025ApJ...978..165H,2024ApJ...974L..28B}.  Statistically, \citet{2026A&A...707A.391S} showed, using bulge--disk decompositions of COSMOS-Web galaxies, that the majority of bulge-dominated galaxies at $z\gtrsim1.5$ are still star forming, suggesting that bulges are largely assembled before their host galaxies quench.  

To understand how these stellar bulges are being built, it is essential to determine where dust-obscured star formation takes place relative to the existing stellar structures.  Submillimeter observations have shown that the dust continuum emission often coincides with these central structures, indicating that the central regions are strongly forming stars under a veil of dust \citep[e.g.,][]{2016ApJ...827L..32B,2017ApJ...834..135T,2019ApJ...882..107R,2020ApJ...901...74T,2022ApJ...933...11I}.
This compact dust emission suggests that ongoing star formation preferentially adds stellar mass to the central regions and may contribute to the in-situ growth of bulges within extended stellar disks.
More recently, \citet{2024Natur.636...69T} showed that the dust emission in submillimeter-bright galaxies is centrally concentrated and spheroidal in shape, resembling the stellar bulges of present-day galaxies.  
However, submillimeter-bright galaxies represent particularly dust-rich and actively star-forming systems.  It remains unclear whether similarly compact dust distributions are common among more typical massive star-forming galaxies around the main sequence and how the dust emission is spatially related to their stellar bulges and disks.
By separating the stellar light into bulge and disk components, the \textit{JWST} images allow the dust distribution to be compared directly with each stellar structure.

The growth of a bulge may, in turn, affect the subsequent star formation in a galaxy.  The molecular gas content determines the amount of fuel available for star formation, while gas depletion time characterizes the efficiency with which this gas is converted into stars.  Theoretical studies have proposed that the gravitational influence of a dominant stellar spheroid can stabilize a gas disk against fragmentation and thereby reduce its star formation efficiency even when a substantial gas reservoir remains \citep{2009ApJ...707..250M}.
However, this mechanism was demonstrated in a zoom-in re-simulation of a single galaxy with simplified treatments of the gas and feedback, and its importance in realistic galaxies, particularly in the gas-rich and turbulent disks typical at high redshift, remains uncertain.
Observationally, centrally suppressed specific SFRs (sSFRs) have been reported for massive star-forming galaxies at $z\sim1$--2, which has been interpreted as evidence for inside-out quenching following the growth of dense central components \citep{2016ApJ...817L...9N,2018ApJ...859...56T}.
In the local universe, longer gas depletion times have been associated with higher central concentrations and early-type morphologies \citep[e.g.,][]{2012ApJ...758...73S,2013MNRAS.432.1914M,2018MNRAS.475.1791C}.
However, star formation in galaxy centers is not universally inefficient.  Spatially resolved studies of nearby galaxies have shown substantial diversity in their central depletion times, with some galaxy centers having shorter depletion times than their surrounding disks \citep{2013AJ....146...19L,2017ApJ...849...26U,2021A&A...656A.133Q}.
Moreover, at $z \sim 0.7$, \citet{2019A&A...622A.105F} found no clear dependence of either molecular gas mass or depletion time on the bulge-to-total ($\mathrm{B/T}$) ratio among massive star-forming galaxies.

Thus it remains unclear to what extent bulge growth is linked to the suppression of star formation and whether such a link is driven by a reduced molecular gas reservoir, a lower star formation efficiency, or both.
In addition, bulge growth may be accompanied by black hole growth, because galaxy mergers and disk instabilities can contribute to both bulge assembly and black hole fueling \citep{2012MNRAS.426..237H}, and AGN feedback associated with black hole growth can suppress star formation in massive galaxies \citep{2024MNRAS.534.3974K}.

In this paper, we investigate these questions using a unique combination of \textit{JWST} and ALMA observations for 46 massive ($\log(M_\ast/M_\odot)>10.6$) star-forming galaxies at $z\sim 1.5$.  All sources are spectroscopically confirmed and have ALMA Band-7 measurements that constrain their dust and molecular gas mass budgets \citep{2026arXiv260523662K}.  We conduct bulge and disk decomposition of the \textit{JWST}/NIRCam images and compare the sizes of the stellar bulges and disks with the spatial extent of the ALMA dust continuum emission.
We also derive the physical properties of the central 1~kpc regions through multi-band spectral energy distribution (SED) fitting.  These measurements allow us to examine whether centrally concentrated dusty star formation contributes to bulge growth, whether galaxies with more prominent bulges differ in their global gas content or star formation efficiency, whether star formation in their central regions is suppressed or enhanced, and how the gas content and depletion time in the central 1~kpc compare with those of the galaxies as a whole.

This paper is organized as follows. 
In Section~\ref{sec:data}, we describe the observational data and global properties of our galaxy sample.
In Section~\ref{sec:analysis}, we present the bulge--disk decomposition of the \textit{JWST}/NIRCam images, and the SED fitting analysis of the central 1~kpc regions.  
We present our results and discuss their implications in Section~\ref{sec:results}. 
The main findings of this study are summarized in Section~\ref{sec:summary}. 
Throughout the paper, we adopt a flat $\Lambda$CDM cosmology with 
$\Omega_\mathrm{\Lambda}=0.69$, 
$\Omega_\mathrm{M}=0.31$, and 
$H_0=67.7~\mathrm{km~s^{-1}~Mpc^{-1}}$ \citep{2020A&A...641A...6P}.  
Magnitudes are quoted in the AB system, and a \citet{2003PASP..115..763C} initial mass function (IMF) is assumed.

\section{Observations, data, and galaxy sample}
\label{sec:data}

The galaxy sample used in this study is defined by the overlap of three observational programs.  The parent sample is drawn from the FMOS-COSMOS survey \citep{2015ApJS..220...12S,2019ApJS..241...10K} and consists of spectroscopically confirmed star-forming galaxies at $z\sim1.5$, identified through their H$\alpha$ emission.
We focus on galaxies observed with ALMA Band~7 and covered by the \textit{JWST}/NIRCam imaging from the COSMOS-Web program \citep{2023ApJ...954...31C}. The sample selection is described below.

\subsection{The FMOS-COSMOS survey}\label{sec:fmos-cosmos}

The FMOS-COSMOS survey\footnote{\url{http://member.ipmu.jp/fmos-cosmos/FMOS-COSMOS.html}} is a large spectroscopic campaign conducted in the COSMOS field with the Fiber Multi-Object Spectrograph (FMOS; \citealt{2010PASJ...62.1135K}) mounted on the Subaru Telescope \citep{2015ApJS..220...12S,2019ApJS..241...10K}. 
FMOS was a NIR fiber spectrograph with a $30\arcmin$-diameter field of view and 400 fibers; it was decommissioned in 2016 in preparation for Subaru's Prime-Focus Spectrograph. The wavelength coverage of FMOS allowed us to observe key rest-frame optical emission lines, such as H$\beta$, [O\,{\sc iii}]$\lambda$5008\,\AA, H$\alpha$, [N\,{\sc ii}], and [S\,{\sc ii}], of galaxies at cosmic noon.
These emission lines are useful to characterize the physical conditions of the ionized gas including the gas-phase metallicity, ionization parameter, and dust extinction \citep[e.g.,][]{2016ApJ...816...23S,2017ApJ...836..164S,2019ApJS..241...10K}. 
\citet{2019ApJS..241...10K} released the redshift and emission line catalog obtained by the FMOS-COSMOS survey, 
which mainly consists of star-forming galaxies with the stellar mass of $\log (M_\ast/M_\odot)= 9.5\textrm{--}11.5$ at $1.43\le z \le 1.74$. 

\subsection{ALMA Band-7 observations}
\label{sec:alma-obs}

Our ALMA Cycle~8 program targeting massive star-forming galaxies from the FMOS-COSMOS catalog was conducted 
in September 2022.  The main aim of this program is to detect dust continuum emission of target galaxies with Band~7 ($\lambda_{\rm obs}=897\, \mu{\rm m}$).
The targets of the ALMA program were selected as follows: 
i) $\log (M_\ast/M_\odot) > 10.8$, 
ii) $\log (\mathrm{{SFR}_{H\alpha}}\, [M_\odot\, \mathrm{yr}^{-1}])>1.3$, 
iii) $\mathrm{S/N}(\mathrm{H\alpha}) > 5$,
and iv) expected to be located in the \textit{JWST}/NIRCam footprint of COSMOS-Web (Section~\ref{sec:cosmos-web}). 
Also, X-ray detected sources from the \textit{Chandra} COSMOS Legacy Survey \citep{2016ApJ...819...62C} are excluded from the target selection. 

A total of 57 star-forming galaxies at $z=1.43$--1.74 satisfy these criteria.  Of these, 56 were observed in our ALMA Cycle~8 program (2021.1.01133.S; PI: D. Kashino), while the remaining source (INDEX 612) had
already been observed in a previous ALMA Band~7 program (2015.1.00568.S; PI: C. Casey).
Although INDEX 612 was included in \citet{2026arXiv260523662K}, we exclude it from the present study because it was serendipitously observed off the phase center in that program, and its data quality differs from that of our Cycle~8 observations.

The detailed description of the data reduction and analysis of the ALMA data is presented in \citet{2026arXiv260523662K}. The spectral windows were set to detect continuum at 334~GHz (897$\mu$m), or $\lambda_{\rm rest}=360\, {\rm \mu m}$ at $z=1.5$. 
The beam size of the final continuum maps is $0.56\arcsec \times 0.44\arcsec$ ($\approx 4.9 \times 3.8~\mathrm{kpc}$ at $z=1.5$) and 
the achieved RMS level is 0.073~$\rm mJy\, beam^{-1}$ over 7.5~GHz. 

We conducted profile fitting of the dust continuum visibilities in the \textit{uv}-plane to obtain the spatial information of the dust continuum emission. 
We used a software package for the calibration and analysis of radio-interferometric data called GILDAS\footnote{\url{http://www.iram.fr/IRAMFR/GILDAS}}, following \citet{2024A&A...684A..23T} and \citet{2025MNRAS.536.3090K}. 
In this work, we assume the Spergel profile with $\nu=0.5$, which corresponds to the S{\'e}rsic profile with $n=1$. 
We set all the other parameters except for $\nu$ free including the central position. 
We obtained the half-light radius ($R_\mathrm{e,dust}$), total flux ($S_\mathrm{897\mu m}$), and the central position of the dust continuum emission at $\lambda_{\rm obs}=897\,\mu{\rm m}$. 
We confirmed that the total fluxes obtained from the profile fitting agree with the fluxes measured on cleaned images within a 3~arcsec aperture.  

\subsection{\textit{JWST}/NIRCam imaging from COSMOS-Web}
\label{sec:cosmos-web}

\begin{figure*}
    \begin{center}
    \includegraphics[width=1\linewidth]{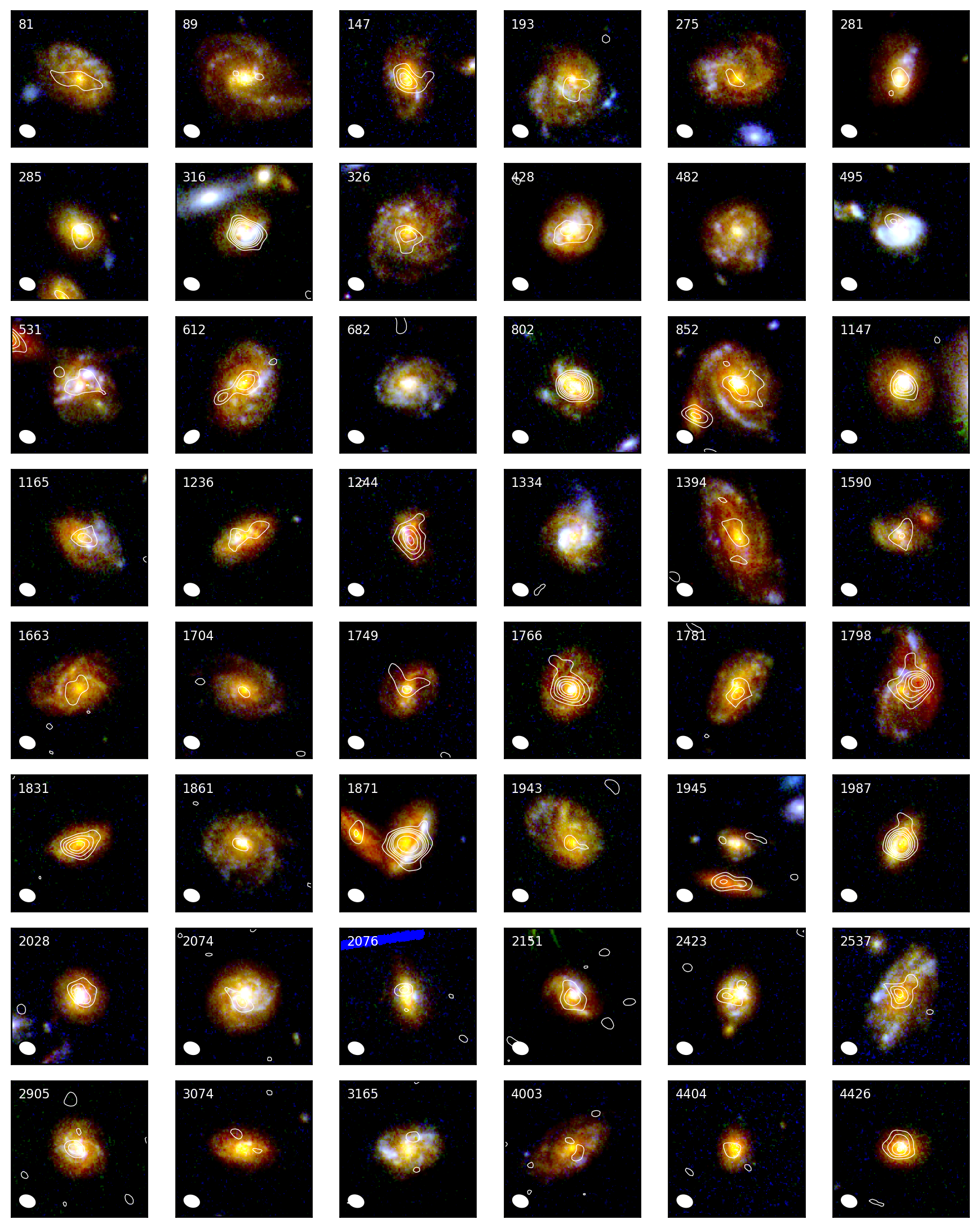}
    \end{center}
	\caption{Three color composite images ($4\arcsec \times 4\arcsec$) of the galaxies in our sample.  The F150W and F277W images from \textit{JWST}/NIRCam and the F814W images from \textit{HST}/ACS are combined. 	The ALMA 897~$\mu$m continuum emission is shown by white contours at 3, 5, 7, 9, 11, and 20$\sigma$ levels.  The ALMA beam size ($\sim 0.56\arcsec \times 0.44\arcsec$) is shown in the lower-left corner in each panel.  Two galaxies shown here are excluded from the final sample of 46 galaxies: INDEX 612 and INDEX 2076 (see text).
	Alt text: Grid of 48 square color images of galaxies, each 4 arcseconds on a side, with contours of the dust continuum emission overlaid and the beam shape drawn in one corner of each panel.}
	\label{fig:rgbmap}
\end{figure*}

COSMOS-Web is a Cycle~1 JWST Treasury program using NIRCam and MIRI \citep{2023ApJ...954...31C}. It covers 0.54~$\rm deg^2$ and 0.19~$\rm deg^2$ in the COSMOS field with NIRCam (F115W, F150W, F277W, and F444W) and MIRI (F770W), respectively. The observations were carried out in multiple epochs beginning in January 2023 and were completed in May 2024. In this paper, we use the NIRCam data obtained in January 2023, April/May 2023, and December 2023/January 2024.

Of the 56 galaxies observed in our ALMA Cycle~8 program, seven fall outside the final NIRCam footprint, because the final footprint differed from the one planned at the time of the ALMA target selection.  In addition, F444W imaging was not available for two other galaxies at the time of our analysis.  We therefore retain 47 galaxies with both ALMA Band~7 data and four-band NIRCam imaging.  Optical imaging in \textit{HST}/ACS F814W is also available for all these sources \citep{2007ApJS..172..196K}.

Figure~\ref{fig:rgbmap} shows three-color composite images (F277W, F150W, and F814W) for our sample of massive star-forming galaxies together with the ALMA continuum (897~$\mu$m) contours overlaid.  Our sample includes a well studied \textit{Herschel}-detected starburst galaxy, PACS-819 \citep[INDEX 316; e.g.,][]{2011ApJ...739L..40R,2015ApJ...812L..23S,2018ApJ...867...92S,2024ApJ...968...15L}. 
The composite image reveals a complex morphology consisting of multiple components with distinct colors.  The detailed analysis of its internal structure and spatially resolved molecular gas properties with \textit{JWST} images and high-resolution ALMA observations is presented by \citet{2024ApJ...968...15L}. 

\subsection{Sample definition and global galaxy properties}
\label{sec:sample}

For our sample, we use the galaxy-wide physical properties estimated from SED fitting with the software CIGALE \citep{2019A&A...622A.103B}, as described in \citet{2026arXiv260523662K}. The fitting is based on the COSMOS2020 multi-wavelength photometry covering the UV to mid-infrared \citep{2022ApJS..258...11W}, superdeblended far-infrared photometry \citep{2018ApJ...864...56J}, and the ALMA Band~7 ($897~\mu$m) fluxes, and provides self-consistent estimates of the total stellar mass, star formation rate (SFR), and dust mass. Here, the SFR is averaged over the past 10~Myr.  No AGN component is included in the galaxy-wide SED fitting, as X-ray-detected AGNs were excluded from the sample. We note that, with this updated SED-fitting analysis, some sources have stellar masses below the original selection threshold of $\log(M_\ast/M_\odot)=10.8$.
The \textit{JWST} photometry is not included in this galaxy-wide SED fitting, but is used for the resolved analysis described below.

The total dust masses derived with CIGALE, adopting the dust emission model of \citet{2007ApJ...657..810D}, are converted into gas masses using a metallicity-dependent gas-to-dust mass ratio. We adopt the relation between gas-phase metallicity and gas-to-dust mass ratio from \citet{2011ApJ...737...12L}. The gas-phase metallicities of the target galaxies were measured from the H$\alpha$ and [N\,\textsc{ii}] emission lines \citep{2019ApJS..241...10K}.  The resulting gas masses include both atomic and molecular phases; following common practice at these redshifts, we assume that the gas reservoir is dominated by molecular gas and refer to these estimates as molecular gas masses hereafter.
Of these 47 galaxies, one source (INDEX 2076) is excluded from the subsequent analysis because the poor quality of its ground-based photometric data prevents the SED fitting from converging to a physically reasonable solution.  The final sample analyzed in this paper therefore consists of 46 galaxies.

\begin{figure}
    \begin{center}
    \includegraphics[width=1\columnwidth]{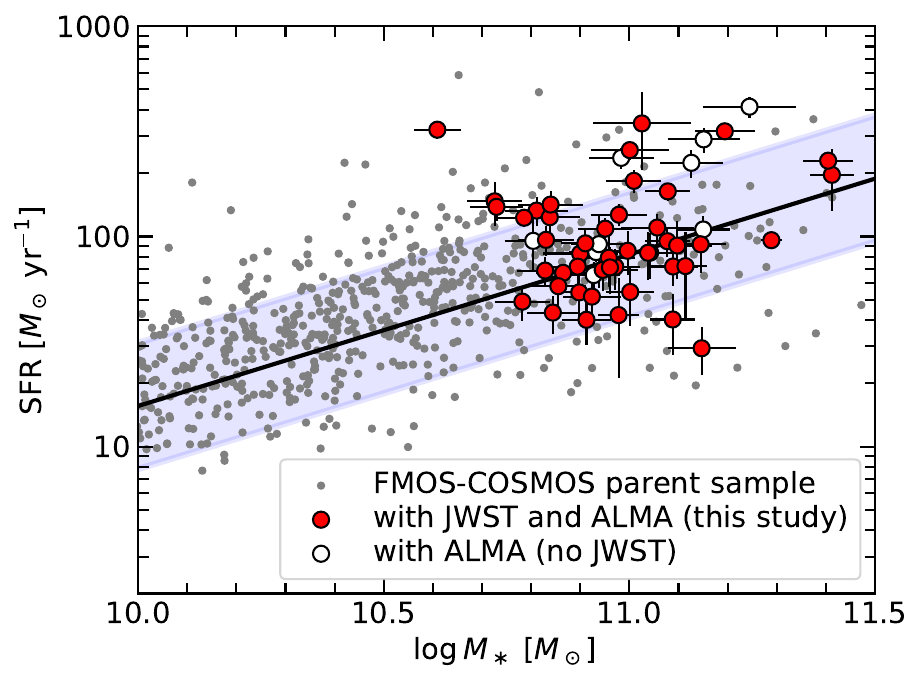}
    \end{center}
	\caption{Stellar mass--SFR diagram of FMOS-COSMOS galaxies at $z\sim1.5$ \citep{2019ApJS..241...10K}. Filled red circles represent the galaxies analyzed in this work with both ALMA Band~7 and \textit{JWST}/NIRCam F444W data, while white filled circles show FMOS galaxies with ALMA Band~7 observations but no available \textit{JWST} imaging. Most of our sample lies within $\pm0.3$~dex of the main-sequence relation at $z=1.5$ from \citet{2014ApJS..214...15S}, shown by the solid line and shaded region.
	Alt text: Scatter plot of star formation rate versus stellar mass. The galaxies analyzed in this work lie mostly within the band around the main-sequence relation.}
	\label{fig:MS}
\end{figure}

Figure~\ref{fig:MS} shows the relation between stellar mass and SFR for the parent FMOS-COSMOS galaxies, highlighting the galaxies analyzed in this study.  Most lie on or near the main sequence at $z=1.5$, within its typical scatter of $\pm 0.3$~dex \citep{2014ApJS..214...15S}. 
Thus, our sample probes massive star-forming galaxies around the main sequence at this epoch, subject to the H$\alpha$ and ALMA selection criteria.
We note, however, that our sample is shaped by several selection steps.  The FMOS-COSMOS targets were selected from the COSMOS photometric catalogs based primarily on their photometric redshifts, $K_s$-band magnitudes, stellar masses, and H$\alpha$ fluxes predicted from SED fitting, and the vast majority of them satisfy the sBzK criterion \citep{2015ApJS..220...12S,2019ApJS..241...10K}.  While the observed galaxies trace the main sequence, the limit on the predicted H$\alpha$ flux biases the sample toward higher SFRs at a given stellar mass, by $\sim0.2$~dex on average \citep{2019ApJS..241...10K}, and against the most heavily obscured galaxies, although the latter effect is less severe at high stellar masses \citep{2015ApJS..220...12S}.  The requirement of a successful H$\alpha$ detection and our additional ALMA target criteria ($\log \mathrm{SFR_{H\alpha}}>1.3$ and $\mathrm{S/N(H\alpha)}>5$) further favor galaxies with higher SFRs.  Our galaxies therefore trace the main sequence of massive galaxies, albeit with a modest bias toward its upper part, and they are dust- and gas-rich systems.  The results presented below should be interpreted with this selection in mind.

\section{Resolved analysis of stellar structures}
\label{sec:analysis}

\subsection{Bulge--disk decomposition}
\label{sec:galight}

We use the F444W images for structural decomposition because at $z \sim 1.5$ they trace rest-frame $\sim 1.8\,\mathrm{\mu m}$ stellar light, which is relatively insensitive to dust attenuation and recent star formation.
We fit the F444W images of the galaxies using GALIGHT\footnote{\url{https://github.com/dartoon/galight}} \citep{2020ApJ...888...37D}, a Python-based open-source package for two-dimensional image fitting, which is built on the image-modeling software lenstronomy \citep{2021JOSS....6.3283B}.  GALIGHT requires science images, noise images, and a model image of the point spread function (PSF) as input.  We used the NIRCam science and noise maps reduced by the COSMOS-Web team \citep{2026ApJ...999..200F}. We also used the PSF model images constructed with PSFEx\footnote{\url{https://www.astromatic.net/software/psfex/}} \citep{2011ASPC..442..435B} by \citet{2025ApJ...979..215T}.  The model PSFs were constructed for each NIRCam mosaic and assigned to the individual targets accordingly. 

We first performed a one-component S\'ersic fit using cutout images with dimensions of 150~pix $\times$ 150~pix, corresponding to $4.5\arcsec \times 4.5\arcsec$ with a pixel scale of 0.03$\arcsec$/pix.  Neighboring objects within the cutout images were fit simultaneously. 
We set the lower and upper limits on the effective radius $R_\mathrm{e}$, S\'ersic index $n$, and axis ratio $q$ as follows: $R_\mathrm{e} < 10\arcsec$, $0.3 < n < 7$, and $0.1 < q < 1$ \citep{2020ApJ...888...37D}.  We also fixed the central positions to the peak positions in the F444W images, determined with SExtractor \citep{1996A&AS..117..393B}, by setting as \texttt{aperture\_center\_focus = True} in GALIGHT. 

We found that most of the sources are not well fit with a single S\'ersic profile. In most cases, a central residual component remains after the one-component fit, indicating that an additional component is required.
We therefore performed two-component S\'ersic fits to the F444W images. 
We used the same upper and lower limits on $R_e$, $n$, and $q$ as in the one-component S\'ersic fit for the two-component fits.  We additionally imposed the following conditions: (i) $R_{\rm e, bulge} < R_{\rm e, disk}$
and (ii) $n_{\rm bulge} > n_{\rm disk}$. 
We fixed the central positions of both the bulge and disk components to the F444W peak positions, as in the one-component fit. 

To evaluate the goodness of fit, we compared the reduced $\chi^2$ values and the Bayesian information criterion (BIC) values returned by GALIGHT between the one- and two-component fits. For all sources, the two-component fits yield lower reduced $\chi ^2$ and BIC values.  In addition, we visually inspected the fitting results (i.e., radial profiles) to confirm whether two components are required to characterize the observed light profiles. 
For INDEX 1945, the disk component is more than 2~mag fainter than the bulge component at all radii out to 2~arcsec; thus, we decided to regard this source as a bulge-dominated system and distinguish it from the other sources in the following analysis. For all other sources, we confirmed that the secondary component is required to reproduce the observed light profiles.  
For two galaxies (INDEX 802 and 1244), the bulge effective radius reaches the imposed limit $R_{\rm e, bulge} = R_{\rm e, disk}$; their decomposition should therefore be regarded as less reliable.

To evaluate the uncertainties in the bulge--disk decomposition with GALIGHT, we use image simulations of bulge--disk systems (L. Yang, private communication; see also \citealt{2026ApJ...999..200F}; \citealt{2025MNRAS.541..750T}), which quantify how the fitted magnitudes and effective radii scatter around the true values as a function of magnitude.  Although these simulations were performed on the NIRCam F356W images, we expect the wavelength dependence to be minor because both F356W and F444W trace the rest-frame NIR structures of galaxies at $z\sim1.5$.

\begin{table*}
\tbl{Summary of the two-component GALIGHT fits to the F444W images and SED-fitting results for the central 1~kpc regions of the galaxies in our sample$^*$.}{
\begin{tabular}{cccccccc}
\hline 
INDEX & $z_{\rm spec}$ & $R_{\rm e, bulge}$ & $R_{\rm e, disk}$ & $\mathrm{B/T}$ & $\log (M_{*,\rm 1kpc}/M_\odot)$ & $\log~(\mathrm{SFR_{1kpc}}/M_\odot\, \mathrm{yr}^{-1})$ & $A_{V,\rm 1kpc}$ \\ 
& & kpc & kpc & & & & mag \\ 
\hline 
81 & 1.525 & $0.88 \pm 0.18$ & $5.51 \pm 0.13$ & $0.23 \pm 0.02$ & $9.71 \pm 0.02$ & $1.61 \pm 0.02$ & $3.21 \pm 0.05$ \\
89 & 1.478 & $1.50 \pm 0.31$ & $9.71 \pm 0.22$ & $0.50 \pm 0.02$ & $10.17 \pm 0.04$ & $1.33 \pm 0.14$ & $1.87 \pm 0.11$ \\
147 & 1.556 & $1.73 \pm 0.36$ & $3.59 \pm 0.08$ & $0.50 \pm 0.02$ & $10.38 \pm 0.02$ & $1.22 \pm 0.02$ & $2.48 \pm 0.01$ \\
193 & 1.470 & $1.19 \pm 0.25$ & $4.76 \pm 0.11$ & $0.18 \pm 0.01$ & $10.04 \pm 0.11$ & $0.93 \pm 0.19$ & $2.01 \pm 0.11$ \\
275 & 1.567 & $2.62 \pm 0.54$ & $6.98 \pm 0.16$ & $0.39 \pm 0.02$ & $9.97 \pm 0.12$ & $0.85 \pm 0.37$ & $2.14 \pm 0.28$ \\
281 & 1.599 & $0.73 \pm 0.15$ & $4.00 \pm 0.09$ & $0.36 \pm 0.02$ & $10.19 \pm 0.02$ & $1.60 \pm 0.02$ & $2.51 \pm 0.01$ \\
285 & 1.455 & $1.76 \pm 0.36$ & $2.10 \pm 0.05$ & $0.78 \pm 0.02$ & $10.27 \pm 0.02$ & $1.79 \pm 0.02$ & $2.63 \pm 0.01$ \\
316 & 1.445 & $1.16 \pm 0.24$ & $2.70 \pm 0.06$ & $0.50 \pm 0.02$ & $9.81 \pm 0.02$ & $1.97 \pm 0.02$ & $3.49 \pm 0.01$ \\
326 & 1.550 & $0.98 \pm 0.20$ & $5.56 \pm 0.13$ & $0.22 \pm 0.02$ & $10.14 \pm 0.04$ & $0.90 \pm 0.10$ & $2.09 \pm 0.09$ \\
428 & 1.636 & $1.98 \pm 0.41$ & $3.78 \pm 0.09$ & $0.41 \pm 0.02$ & $10.21 \pm 0.02$ & $1.07 \pm 0.02$ & $1.66 \pm 0.01$ \\
482 & 1.604 & $0.71 \pm 0.15$ & $4.96 \pm 0.11$ & $0.16 \pm 0.01$ & $10.07 \pm 0.02$ & $0.22 \pm 0.03$ & $0.82 \pm 0.01$ \\
495 & 1.485 & $1.62 \pm 0.33$ & $3.48 \pm 0.08$ & $0.27 \pm 0.02$ & $9.72 \pm 0.02$ & $0.95 \pm 0.02$ & $1.26 \pm 0.01$ \\
531 & 1.631 & $3.74 \pm 0.78$ & $4.04 \pm 0.09$ & $0.50 \pm 0.02$ & $10.04 \pm 0.21$ & $1.62 \pm 0.23$ & $2.32 \pm 0.16$ \\
682 & 1.501 & $1.31 \pm 0.27$ & $4.35 \pm 0.10$ & $0.40 \pm 0.02$ & $9.86 \pm 0.06$ & $0.82 \pm 0.12$ & $1.12 \pm 0.04$ \\
802 & 1.468 & $2.41 \pm 0.50$ & $2.41 \pm 0.06$ & $0.32 \pm 0.02$ & $10.09 \pm 0.02$ & $1.97 \pm 0.02$ & $3.12 \pm 0.01$ \\
852 & 1.557 & $1.40 \pm 0.29$ & $5.40 \pm 0.12$ & $0.33 \pm 0.02$ & $10.29 \pm 0.02$ & $1.31 \pm 0.02$ & $1.85 \pm 0.01$ \\
1147 & 1.482 & $1.34 \pm 0.28$ & $6.49 \pm 0.15$ & $0.81 \pm 0.02$ & $10.25 \pm 0.02$ & $1.79 \pm 0.02$ & $2.28 \pm 0.01$ \\
1165 & 1.551 & $1.58 \pm 0.33$ & $4.22 \pm 0.10$ & $0.20 \pm 0.02$ & $9.83 \pm 0.15$ & $1.19 \pm 0.17$ & $2.42 \pm 0.22$ \\
1236 & 1.439 & $2.63 \pm 0.54$ & $4.21 \pm 0.10$ & $0.27 \pm 0.02$ & $9.82 \pm 0.03$ & $1.15 \pm 0.07$ & $2.39 \pm 0.07$ \\
1244 & 1.651 & $2.86 \pm 0.59$ & $2.86 \pm 0.07$ & $0.15 \pm 0.01$ & $10.01 \pm 0.02$ & $1.05 \pm 0.05$ & $3.67 \pm 0.03$ \\
1334 & 1.514 & $2.65 \pm 0.55$ & $4.27 \pm 0.10$ & $0.42 \pm 0.02$ & $9.77 \pm 0.07$ & $1.37 \pm 0.18$ & $2.01 \pm 0.29$ \\
1394 & 1.699 & $5.29 \pm 1.10$ & $9.04 \pm 0.21$ & $0.67 \pm 0.02$ & $10.04 \pm 0.02$ & $1.46 \pm 0.02$ & $2.70 \pm 0.02$ \\
1590 & 1.686 & $1.47 \pm 0.30$ & $4.07 \pm 0.09$ & $0.40 \pm 0.02$ & $9.83 \pm 0.02$ & $0.91 \pm 0.08$ & $2.08 \pm 0.01$ \\
1663 & 1.604 & $0.69 \pm 0.14$ & $4.70 \pm 0.11$ & $0.15 \pm 0.01$ & $9.99 \pm 0.13$ & $0.93 \pm 0.24$ & $2.35 \pm 0.28$ \\
1704 & 1.673 & $0.96 \pm 0.20$ & $3.95 \pm 0.09$ & $0.06 \pm 0.01$ & $9.87 \pm 0.08$ & $1.06 \pm 0.14$ & $2.14 \pm 0.17$ \\
1749 & 1.611 & $2.04 \pm 0.42$ & $5.60 \pm 0.13$ & $0.68 \pm 0.02$ & $10.10 \pm 0.02$ & $1.38 \pm 0.05$ & $2.51 \pm 0.01$ \\
1766 & 1.673 & $1.28 \pm 0.27$ & $5.05 \pm 0.12$ & $0.49 \pm 0.02$ & $10.20 \pm 0.02$ & $1.35 \pm 0.02$ & $2.07 \pm 0.01$ \\
1781 & 1.458 & $1.36 \pm 0.28$ & $5.28 \pm 0.12$ & $0.34 \pm 0.02$ & $10.09 \pm 0.06$ & $1.50 \pm 0.17$ & $3.01 \pm 0.30$ \\
1798 & 1.656 & $4.25 \pm 0.88$ & $8.90 \pm 0.20$ & $0.45 \pm 0.02$ & $9.78 \pm 0.05$ & $1.09 \pm 0.11$ & $2.51 \pm 0.08$ \\
1831 & 1.509 & $1.85 \pm 0.38$ & $4.22 \pm 0.10$ & $0.60 \pm 0.02$ & $10.14 \pm 0.13$ & $1.79 \pm 0.32$ & $3.86 \pm 0.41$ \\
1861 & 1.459 & $0.98 \pm 0.20$ & $5.40 \pm 0.12$ & $0.31 \pm 0.02$ & $10.10 \pm 0.04$ & $0.75 \pm 0.22$ & $1.85 \pm 0.12$ \\
1871 & 1.533 & $1.11 \pm 0.23$ & $5.08 \pm 0.12$ & $0.40 \pm 0.02$ & $10.49 \pm 0.04$ & $1.71 \pm 0.23$ & $3.95 \pm 0.33$ \\
1943 & 1.483 & $0.64 \pm 0.13$ & $4.79 \pm 0.11$ & $0.13 \pm 0.01$ & $10.00 \pm 0.13$ & $0.81 \pm 0.30$ & $2.15 \pm 0.17$ \\
1945$^\dag$ & 1.445 & $1.14$ & -- & $1.00$ & $10.02 \pm 0.04$ & $1.14 \pm 0.12$ & $2.48 \pm 0.03$ \\
1987 & 1.626 & $1.51 \pm 0.31$ & $2.68 \pm 0.06$ & $0.48 \pm 0.02$ & $10.56 \pm 0.02$ & $1.44 \pm 0.02$ & $2.88 \pm 0.01$ \\
2028 & 1.553 & $1.24 \pm 0.26$ & $2.35 \pm 0.05$ & $0.39 \pm 0.02$ & $10.18 \pm 0.02$ & $1.04 \pm 0.02$ & $1.27 \pm 0.01$ \\
2074 & 1.462 & $1.89 \pm 0.39$ & $4.17 \pm 0.10$ & $0.40 \pm 0.02$ & $10.03 \pm 0.10$ & $1.18 \pm 0.23$ & $1.68 \pm 0.18$ \\
2151 & 1.583 & $1.80 \pm 0.37$ & $4.15 \pm 0.10$ & $0.58 \pm 0.02$ & $10.00 \pm 0.02$ & $1.53 \pm 0.02$ & $2.12 \pm 0.01$ \\
2423 & 1.487 & $1.51 \pm 0.31$ & $4.02 \pm 0.09$ & $0.62 \pm 0.02$ & $9.96 \pm 0.02$ & $1.55 \pm 0.02$ & $2.28 \pm 0.01$ \\
2537 & 1.455 & $2.09 \pm 0.43$ & $7.40 \pm 0.17$ & $0.31 \pm 0.02$ & $9.69 \pm 0.11$ & $1.44 \pm 0.14$ & $3.21 \pm 0.16$ \\
2905 & 1.548 & $1.85 \pm 0.38$ & $3.47 \pm 0.08$ & $0.44 \pm 0.02$ & $10.15 \pm 0.02$ & $0.65 \pm 0.02$ & $1.24 \pm 0.01$ \\
3074 & 1.558 & $1.39 \pm 0.29$ & $3.26 \pm 0.07$ & $0.34 \pm 0.02$ & $10.21 \pm 0.08$ & $1.15 \pm 0.08$ & $2.11 \pm 0.15$ \\
3165 & 1.438 & $1.47 \pm 0.31$ & $4.59 \pm 0.11$ & $0.42 \pm 0.02$ & $9.92 \pm 0.02$ & $0.99 \pm 0.06$ & $2.06 \pm 0.02$ \\
4003 & 1.580 & $1.02 \pm 0.21$ & $5.57 \pm 0.13$ & $0.17 \pm 0.01$ & $9.86 \pm 0.10$ & $0.67 \pm 0.10$ & $2.02 \pm 0.08$ \\
4404 & 1.492 & $0.89 \pm 0.19$ & $2.15 \pm 0.05$ & $0.42 \pm 0.02$ & $10.09 \pm 0.17$ & $1.40 \pm 0.22$ & $2.57 \pm 0.34$ \\
4426 & 1.452 & $0.48 \pm 0.10$ & $1.94 \pm 0.04$ & $0.22 \pm 0.02$ & $10.24 \pm 0.02$ & $1.33 \pm 0.02$ & $2.42 \pm 0.03$ \\\hline
\end{tabular}}
\label{tab:summary_jwst}
\begin{tabnote}
$^*$ $R_{\rm e,bulge}$ and $R_{\rm e,disk}$ are the effective radii of the bulge and disk components, respectively, measured from the two-component GALIGHT fits to the F444W images. The quantities $M_\ast$, SFR, and $A_V$ are derived from SED fitting for the central 1~kpc regions using the \textit{JWST}+\textit{HST} photometry. The uncertainties on $R_{\rm e}$ and $\mathrm{B/T}$ are estimated from image simulations (see Section~\ref{sec:galight}).\\
$^\dag$ Bulge-dominated system, whose disk component is negligible at all radii out to 2~arcsec.  The $\mathrm{B/T}$ value is set to unity.
\end{tabnote}
\end{table*}

The effective radii of bulge and disk and the bulge-to-total flux ratio, $\mathrm{B/T} = \mathrm{bulge/(bulge+disk)}$, measured from the F444W images are summarized in Table~\ref{tab:summary_jwst}, together with their uncertainties estimated from these simulations.  We note that these $\mathrm{B/T}$ values are light-weighted rather than mass-weighted and may be underestimated if the bulge is redder or more strongly attenuated than the disk. As shown later in Section~\ref{sec:results_1kpc}, the attenuation within the central 1~kpc is systematically higher than the global attenuation, with a median difference of $A_{V,{\rm 1kpc}}-A_{V,{\rm tot}}=0.89$~mag and a maximum difference of 2.44~mag. Adopting $A_{1.8\mu\mathrm{m}}=0.16A_V$ for the Calzetti attenuation curve \citep{2000ApJ...533..682C}, where rest-frame 1.8~$\mu$m is representative of the wavelength probed by F444W for our galaxies, the central-to-total flux ratio could be underestimated by approximately 12\% typically and by up to 30\% in the most extreme case. We therefore expect differential attenuation to introduce only a limited bias. This relatively weak sensitivity to dust is an important advantage of using F444W, which probes the rest-frame near-infrared at the redshifts of our sample.  
Because the fits include only smooth bulge and disk components, light from bright stellar clumps could be assigned to either component and add uncertainty to individual B/T measurements \citep{2025MNRAS.536.3090K}.

Examples of the output plots from the two-component fits are presented in appendix 2, and those for all galaxies are available online.

\subsection{SED fitting of the central 1~kpc}
\label{sec:sedfit_center}

To characterize the physical properties of the central regions of the massive star-forming galaxies, we performed SED fitting with CIGALE using photometry measured within a central 1~kpc radius aperture in five bands: \textit{HST}/ACS F814W and \textit{JWST}/NIRCam F115W, F150W, F277W, and F444W.

Before measuring the central photometry, we matched the PSF of each image to that of the F444W image.  For the PSF matching, we constructed the convolution kernel from the PSFEx PSF models  \citep{2025ApJ...979..215T} using piXedfit\footnote{\url{https://github.com/aabdurrouf/piXedfit}} 
\citep{2021ApJS..254...15A}.
We then created the PSF-matched cutout images of the F814W, F115W, F150W, and F277W for each target. 

We performed aperture photometry with a radius of 0.118~arcsec ($\approx1$~kpc at $z=1.5$) using photutils, fixing the aperture center to the peak position in the F444W images. 
This aperture radius is comparable to the FWHM of the F444W image PSF ($\approx 0.14\arcsec$).  The central photometry is therefore PSF-limited and includes some light originating from outside the central 1~kpc.  The uncertainty in the aperture photometry for each filter was estimated as the standard deviation of fluxes within 1000 apertures placed at random sky positions. 

When running CIGALE with the central photometry, we slightly modified the parameter settings from those used for total photometry in \citet{2026arXiv260523662K}. 
We allowed a higher metallicity solution for both gas and stars ($Z=0.02$ in addition to 0.008) and two additional values for the difference between the color excess for the stellar and emission line component, $E(B-V)_{\rm star}/E(B-V)_{\rm line}=0.66$ and 1.0, in addition to 0.44.  The SED models include nebular emission lines, but do not include an AGN component.  The inferred stellar mass, SFR, and dust attenuation $A_V$ within the central 1~kpc are summarized in Table~\ref{tab:summary_jwst}.  Unlike the galaxy-wide SED fitting (Section \ref{sec:sample}), the central SED fitting does not include infrared photometry; we discuss the implications of this difference in Section \ref{sec:results_1kpc}.

\section{Results and discussion}
\label{sec:results}

The JWST color images shown in Figure~\ref{fig:rgbmap} provide an overview of the resolved structures of the sample. Most galaxies show red central regions and extended bluer structures, broadly consistent with bulge and disk components. Many also exhibit spiral arms and bright clumps, as further examined in \citet{2025MNRAS.537..402K,2025ApJ...979L..44K,2026ApJ...997..247K}. A few galaxies are likely interacting or merging systems (INDEX~316, 852, and 1798; see also appendix 1), or have a clearly irregular morphology (INDEX~1244); because they represent only a small fraction of the sample, they are analyzed together with the remaining galaxies below.

\subsection{Stellar structures of massive star-forming galaxies}
\label{sec:btratio}

\begin{figure*}[h]
    \begin{center}
    \includegraphics[width=0.4\textwidth]{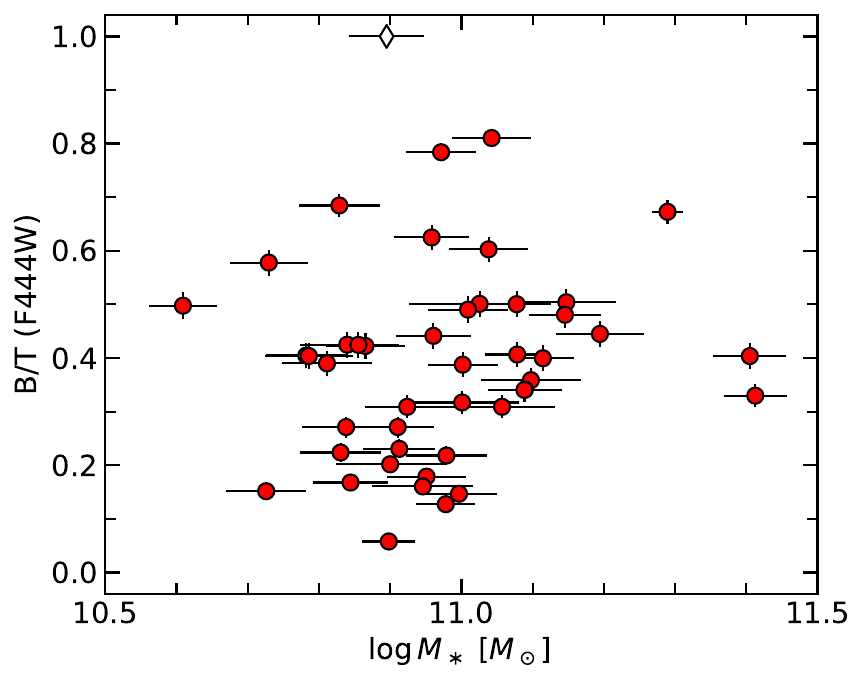}
    \includegraphics[width=0.4\textwidth]{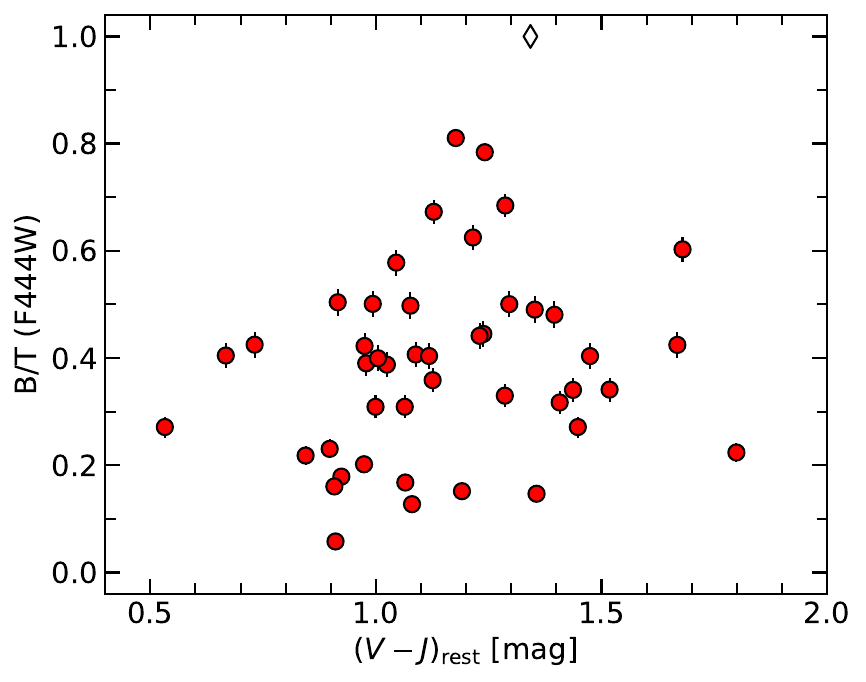}
    \end{center}
    \caption{
	(Left) Bulge-to-total ratio ($\mathrm{B/T}$) measured from the F444W images as a function of total stellar mass. Massive star-forming galaxies at $z\sim1.5$ exhibit a wide range of $\mathrm{B/T}$ ratio given stellar mass. 
	(Right) $\mathrm{B/T}$ as a function of the rest-frame ($V-J$) color.  In both panels, the bulge-dominated galaxy is shown as an open diamond, with $\mathrm{B/T}$ set to unity.
	Alt text: Two scatter plots of the bulge-to-total ratio versus total stellar mass in the left panel and versus rest-frame V minus J color in the right panel, both showing a wide spread of the ratio.} 
	\label{fig:mass-bt}
\end{figure*}

Using the two-component decomposition described in Section~\ref{sec:galight}, we investigate structural properties of the massive star-forming galaxies in our sample. The left panel of Figure~\ref{fig:mass-bt} shows the bulge-to-total flux ratio (B/T) as a function of total stellar mass.  Because the F444W images probe the rest-frame near-infrared at $z \sim 1.5$, the measured $\mathrm{B/T}$ ratio can be regarded as an approximate proxy for the fraction of stellar mass contained in the bulge component \citep{2024ApJ...960...53V}.  Our sample spans a wide range of $\mathrm{B/T}$, from 0.06 to 0.81 (excluding a bulge-dominated system).  The median $\mathrm{B/T}$ of our sample (0.40) and its dispersion are consistent with those reported by \citet{2014ApJ...788...11L} for star-forming galaxies with $\log (M_\ast/M_\odot) \sim 11 $ at $0.5 < z < 2.5$.  Because the stellar mass range of our sample is relatively narrow by construction, any dependence of B/T on stellar mass is difficult to assess.  A Spearman rank-correlation test yields $\rho_{\mathrm{S}}=0.159$ and $p=0.29$, indicating no significant correlation.  The right panel shows $\mathrm{B/T}$ as a function of the rest-frame $(V-J)$ color, estimated from the best-fit CIGALE SED model to the total photometry.  This relation is also weak and not statistically significant, with $\rho_{\mathrm{S}}=0.244$ and $p=0.103$.  Although these galaxies are among the most massive star-forming systems at this epoch, the wide range of B/T ratios at similar stellar masses may reflect different stages of bulge assembly, consistent with bulge growth being still ongoing in many systems.

\begin{figure}
    \begin{center}
    \includegraphics[width=0.45\textwidth]{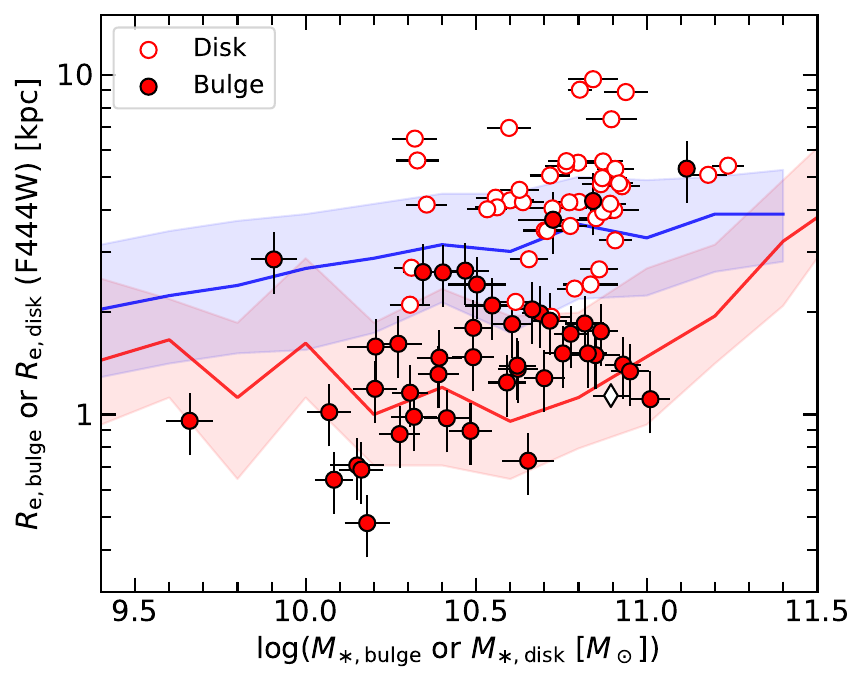}
    \end{center}
    \caption{Mass--size relation for the bulge (red filled circles) and disk (white filled circles) components.  The blue and red solid lines show the mass--size relations for star-forming and quiescent galaxies at similar redshifts from \citet{2024ApJ...960...53V}, respectively. 	The shaded regions correspond to the 16th--84th percentiles. The stellar masses and effective radii of the bulge components in our massive star-forming galaxies are comparable to those of quiescent galaxies at similar redshift.
	Alt text: Scatter plot of effective radius versus stellar mass for the bulge and disk components, with reference relations for star-forming and quiescent galaxies; the bulges lie close to the quiescent relation.} 
	\label{fig:mass-size-jwst}
\end{figure}

Figure~\ref{fig:mass-size-jwst} shows the sizes for the bulge and disk components as a function of their respective stellar masses.  The stellar masses of the bulge and disk components, $M_{\ast,\rm bulge}$ and $M_{\ast,\rm disk}$, are estimated by multiplying the total stellar mass by the corresponding F444W bulge and disk flux fractions.  
These component masses therefore assume similar F444W mass-to-light ratios for the bulge and disk and should be regarded as approximate.
The sizes of the disks (bulges) range from 1.9 to 9.7~kpc (0.48--5.3~kpc), with median values of 4.2~kpc (1.5~kpc).  For comparison, we show the mass--size relations of star-forming and quiescent galaxies at $z\sim1.5$ from \citet{2024ApJ...960...53V}.  Note that these relations are based on one-component fits.  The bulges of our massive star-forming galaxies are comparable in size to the general quiescent galaxy population at similar stellar masses and redshifts. 

\subsection{Global star-formation and gas properties as a function of B/T}
\label{sec:bt_vs_gas}

\begin{figure*}
\begin{center}
\includegraphics[width=0.33\textwidth]{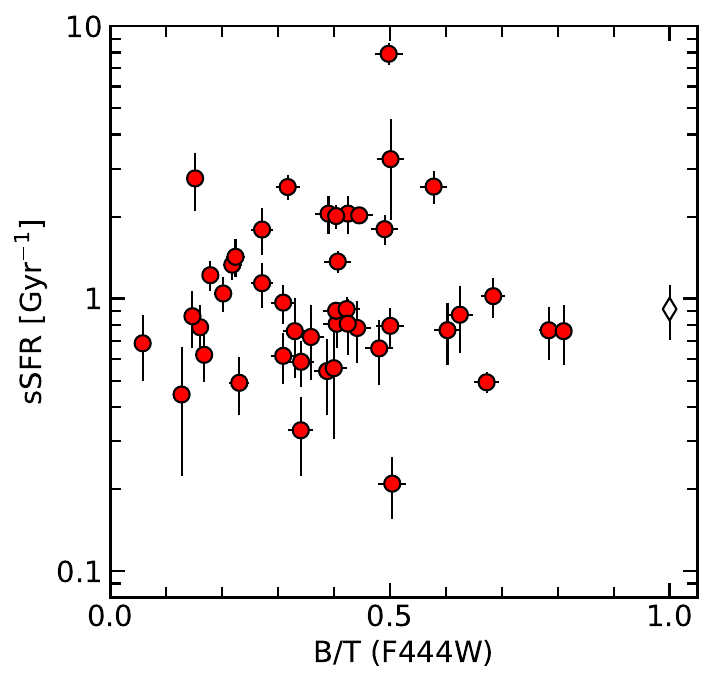}
\includegraphics[width=0.33\textwidth]{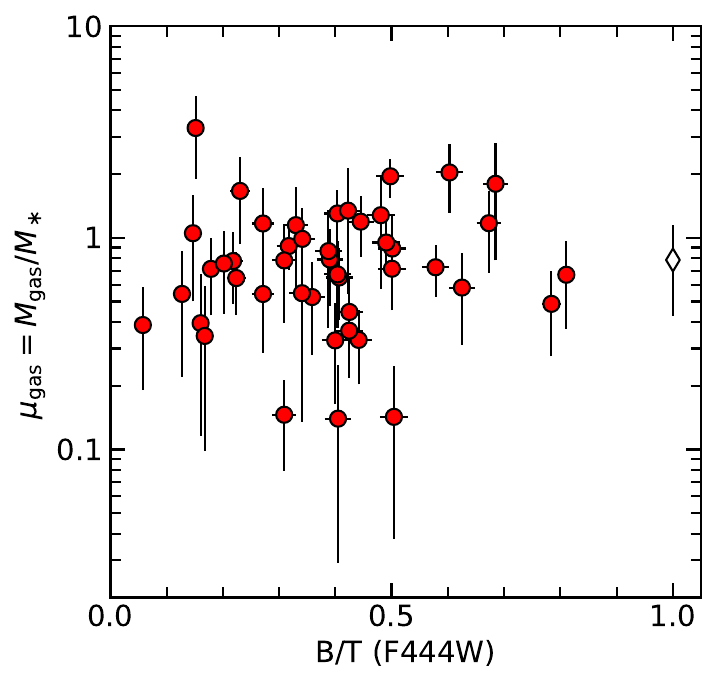}
\includegraphics[width=0.33\textwidth]{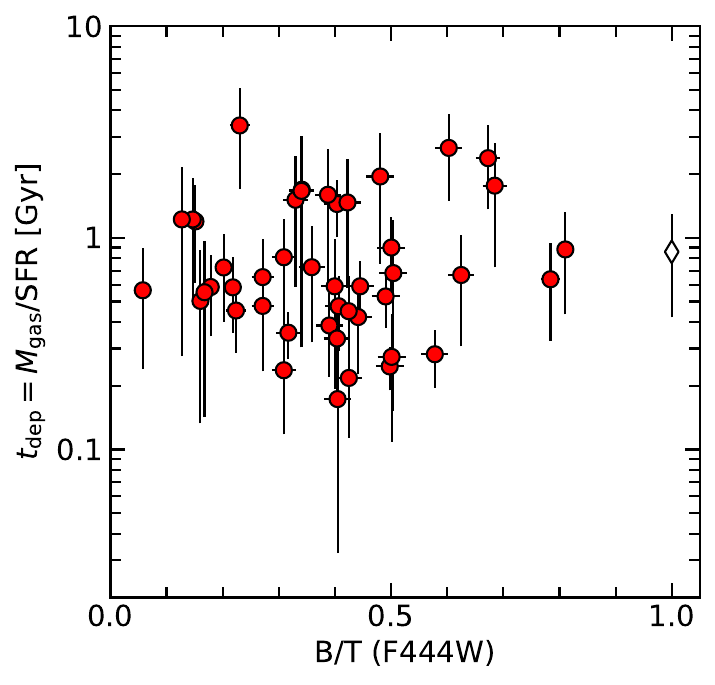}
\end{center}
	\caption{Galaxy-wide (total) specific SFR (left), gas-to-stellar mass ratio (middle), and depletion time (right) as a function of $\mathrm{B/T}$ for our sample. 	A bulge-dominated system is shown with an open diamond.  No statistically significant correlation is found between $\mathrm{B/T}$ and any of these quantities.
	Alt text: Three scatter plots of galaxy-wide specific star formation rate, gas-to-stellar mass ratio, and gas depletion time versus the bulge-to-total ratio.}
	\label{fig:btratio_gas}
\end{figure*}

We assess whether the global properties of massive star-forming galaxies at $z \sim 1.5$ depend on the prominence of the bulge component. Figure~\ref{fig:btratio_gas} shows the galaxy-wide specific SFR ($\mathrm{sSFR_{tot}}=\mathrm{SFR_{tot}}/M_\ast$), gas fraction ($\mu_\mathrm{gas} = M_\mathrm{gas,tot}/M_\ast$), and gas depletion time ($t_{\rm dep,tot} = M_\mathrm{gas,tot}/\mathrm{SFR_{tot}}$) as a function of the $\mathrm{B/T}$ ratio. 
We perform a Spearman correlation test for each quantity to examine whether the global star-formation activity and molecular gas properties are correlated with the $\mathrm{B/T}$ ratio. 

We find no statistically significant correlations between the $\mathrm{B/T}$ ratio and any of these quantities, with small Spearman correlation coefficients in all cases ($|\rho_\mathrm{S}|<0.13$).  
These results suggest that, among massive star-forming galaxies near the main sequence at $z\sim 1.5$, the prominence of the bulge is not strongly associated with the global gas content or star-formation efficiency.  This is consistent with the results of \citet{2019A&A...622A.105F} at $z\sim0.7$, and may indicate that these galaxies continue to be efficiently fueled by gas inflow from their surroundings.

We note, however, that our sample consists of massive galaxies on the main sequence at this redshift, with a modest bias toward higher SFRs (Section~\ref{sec:sample}), and does not include quiescent galaxies or systems with strongly suppressed star formation.  The absence of a dependence on B/T therefore applies to this population and may not hold for massive galaxies in general (see also Section~\ref{sec:implications}).  A wider dynamic range in star formation activity, including galaxies far below the main sequence, is required to investigate whether bulge growth is linked to suppressed star formation, as found in the local universe \citep{2011MNRAS.415...32S,2012ApJ...758...73S}.

\subsection{Dust continuum sizes relative to stellar bulges and disks}
\label{sec:bulge_dust_comparison}

\begin{figure}
\begin{center}
    \includegraphics[height=0.4\textwidth]{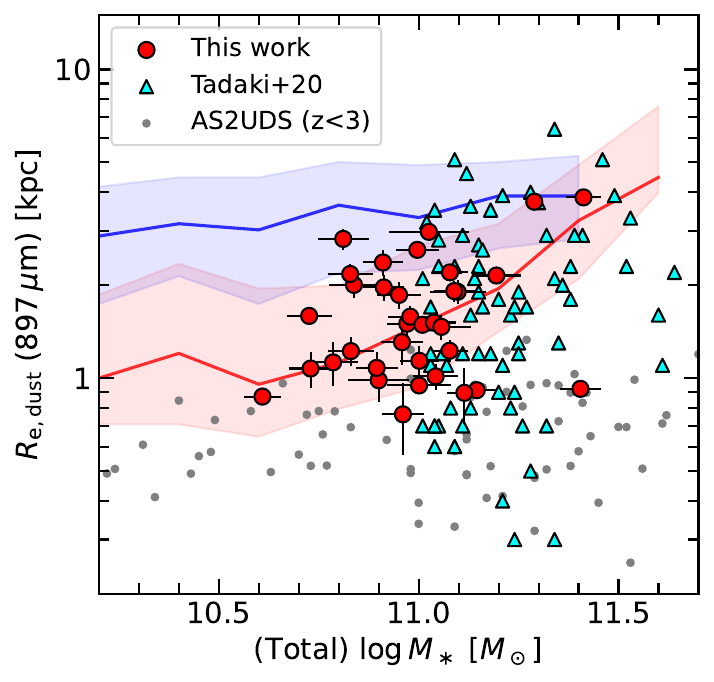}
    \includegraphics[height=0.4\textwidth]{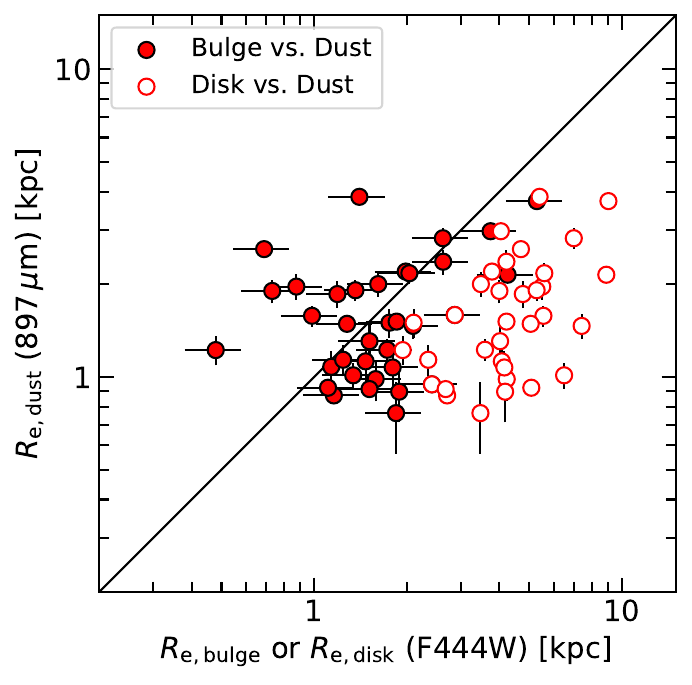}
\end{center}
	\caption{(Top) Effective radius ($R_{\rm e,dust}$) measured at 897~$\mu$m as a function of stellar mass.  Red circles show our subset of the galaxies detected at $\mathrm{S/N} \ge 5$ at 897~$\mu$m.  Results for main-sequence galaxies \citep{2020ApJ...901...74T} and SMGs from AS2UDS \citep{2019MNRAS.490.4956G,2020MNRAS.494.3828D} at $z \sim 1\textrm{--}3$ are also shown for comparison. 	The blue and red solid lines show the mass--size relations from \citet[][same as Figure \ref{fig:mass-size-jwst}]{2024ApJ...960...53V}.  The dust continuum emission in the massive star-forming galaxies is generally compact, comparable to quiescent populations at the same redshift. 
	(Bottom) Comparison between the dust sizes and the effective radii of the bulge and disk components measured from the F444W images.
	Alt text: Two scatter plots. The top panel shows the dust effective radius versus stellar mass compared with literature samples and size relations; the bottom panel compares the dust size with the bulge and disk sizes.}
	\label{fig:alma-size}
\end{figure}

Figure~\ref{fig:alma-size} shows the sizes of the dust continuum emission derived from model fits in the \textit{uv}-plane (Section~\ref{sec:alma-obs}).  The individual measurements are presented in appendix 1.  Here we restrict the analysis to the 35 sources with $\rm S/N\ge5$ in the 897~$\mu$m flux measurements from \textit{uv}-plane fits, for which robust size measurements can be obtained.

The upper panel shows the dust continuum effective radius as a function of total stellar mass.  The dust sizes range from 0.76 to 3.85~kpc, with a median size of 1.50~kpc.  For comparison, we also show the results of dust continuum size measurements with ALMA Band-7 for star-forming galaxies at $z=1\textrm{--}3$ from the literature.  Our dust sizes are broadly consistent at a given stellar mass with those measured by \citet{2020ApJ...901...74T} for massive star-forming galaxies at $z\sim2$.

By contrast, the dust continuum sizes of our galaxies appear to be systematically larger than those of submillimeter-selected galaxies at similar redshifts from AS2UDS \citep{2019MNRAS.490.4956G,2020MNRAS.494.3828D}; see also \citet{2021MNRAS.502.3426S}. \citet{2019MNRAS.490.4956G} found only a weak dependence of dust continuum size on 870~$\mu$m flux density over a wide range of submillimeter fluxes, suggesting that the compact sizes of bright SMGs are not simply a consequence of their higher submillimeter fluxes. The larger dust continuum sizes of our galaxies may therefore reflect differences between stellar-mass-selected main-sequence galaxies and submillimeter-selected systems, with the latter preferentially hosting more compact and intense obscured star formation.

The lower panel compares the dust sizes with the effective radii of the bulge and disk components measured from the F444W images.  The dust continuum emission has a spatial extent comparable to that of the stellar bulge, broadly consistent with \citet{2025ApJ...978..165H}, while it is smaller than the stellar disks in all sources with a disk component.  A similarly compact distribution of star formation relative to the stellar component has been reported for \textit{Herschel}-selected galaxies at $1.1<z<1.7$ \citep{2019ApJ...877L..23P,2021MNRAS.508.5217P}.  In particular, \citet{2019ApJ...877L..23P} showed that the spatial extent of star-forming gas traced by CO and dust continuum emission can be substantially smaller than that of the rest-frame near-infrared stellar emission, including for massive galaxies on the main sequence.  

\begin{figure}
\begin{center}
    \includegraphics[height=0.4\textwidth]{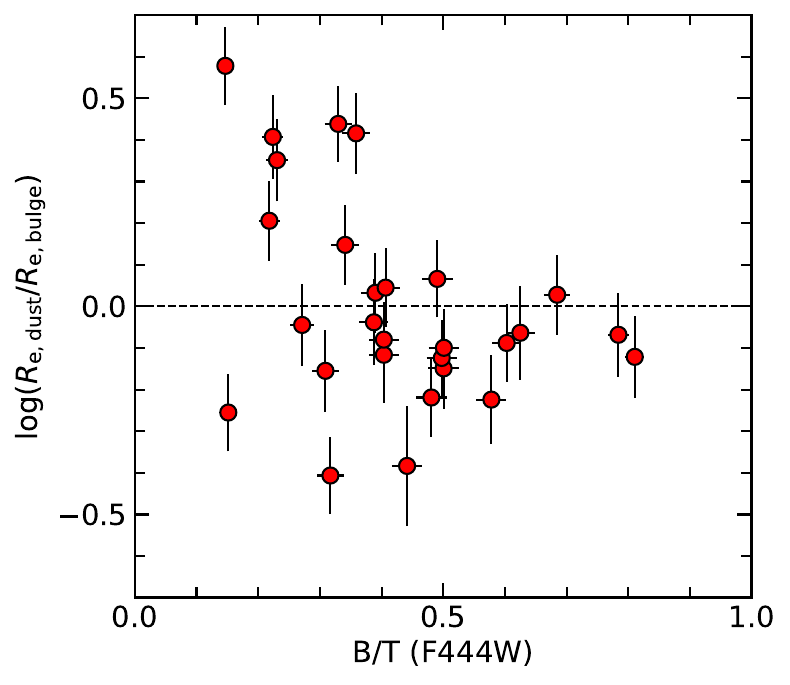}
\end{center}
	\caption{Size ratio between the 897$\mu$m dust emission and the 4.4$\mu$m bulge component ($R_{\rm e,dust}/R_{\rm e,bulge}$) as a function of $\mathrm{B/T}$ ratio.  Here we show only the bulge--dust aligned subsample of 28 galaxies.	The horizontal dashed line indicates equal sizes of the stellar bulge and dust emission.
	Alt text: Scatter plot of the ratio of the dust size to the bulge size versus the bulge-to-total ratio for 28 galaxies, with a horizontal line marking equal sizes.}
	\label{fig:BT_Rratio}
\end{figure}

To identify sources suitable for a direct comparison between the dust emission and stellar bulge, we examined the positional offsets between the F444W peak, which traces the stellar bulge position, and the best-fit center of the dust continuum. The offsets are shown in appendix~1. For 28 of the 35 sources (80\%), the dust and bulge positions are consistent with being spatially coincident within 1~kpc ($\sim0.118\arcsec$), taking the positional uncertainties into account. We refer to these sources as the bulge--dust aligned subsample and use them in the following source-by-source comparison.

In Figure~\ref{fig:BT_Rratio}, we compare the sizes of the bulge component and the dust emission for the bulge--dust aligned subsample and show the size ratio ($R_{\rm e,dust}/R_{\rm e,bulge}$) as a function of B/T ratio.  Seventeen out of 28 sources (61\%) have dust emission that is more compact than the stellar bulge.  Galaxies with $R_{\rm e,dust}/R_{\rm e,bulge} < 1$ span a wide range of B/T ratios.  On the other hand, galaxies whose dust emission is clearly more extended than the bulge ($R_{\rm e,dust}/R_{\rm e,bulge} > 1.2$) all have relatively small B/T ratios of $\lesssim 0.4$, whereas those with $\mathrm{B/T}\gtrsim 0.4$ have size ratios consistent with or below unity.

This distribution may be consistent with an outside-in picture of bulge growth, in which dusty star formation becomes progressively concentrated toward the center, so that compact dusty star formation precedes the establishment of a prominent stellar bulge \citep{2017ApJ...834..135T,2020ApJ...901...74T}.  However, the substantial scatter prevents us from establishing a clear evolutionary sequence.

\subsection{Dust attenuation and star formation in the central 1~kpc}
\label{sec:results_1kpc}

\begin{figure*}
\begin{center}
\includegraphics[height=0.31\textwidth]{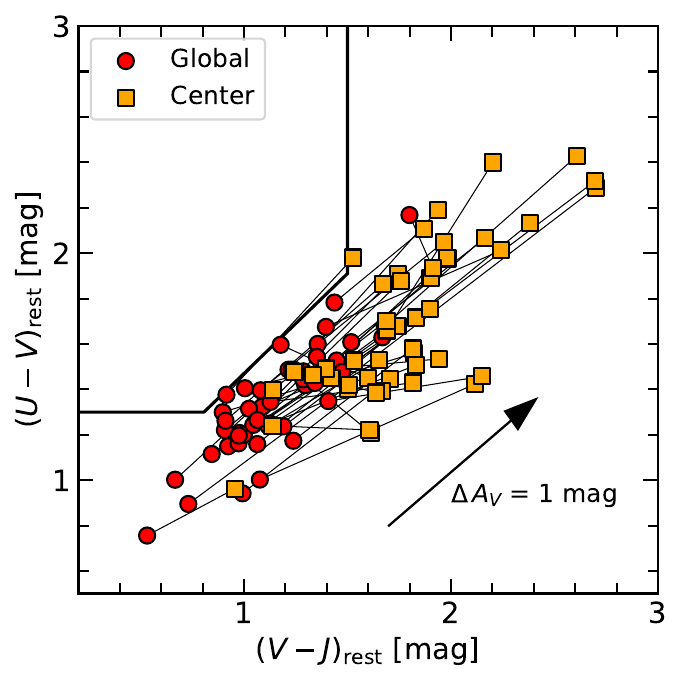}
\includegraphics[height=0.31\textwidth]{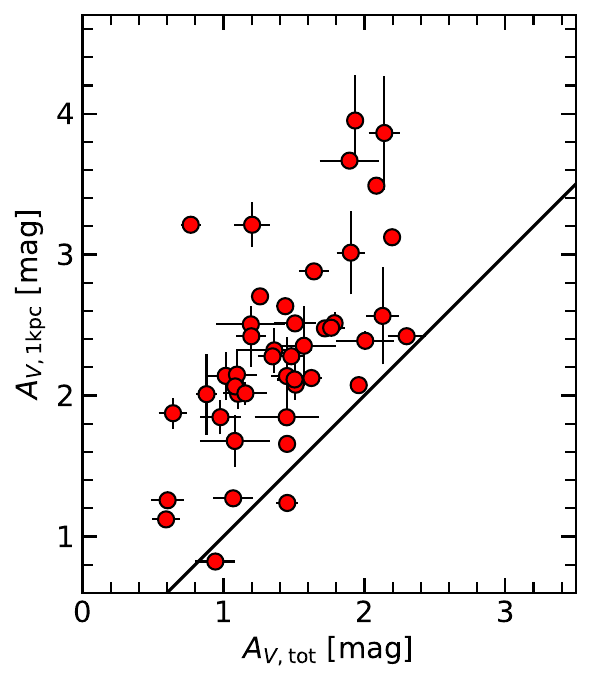}
\includegraphics[height=0.31\textwidth]{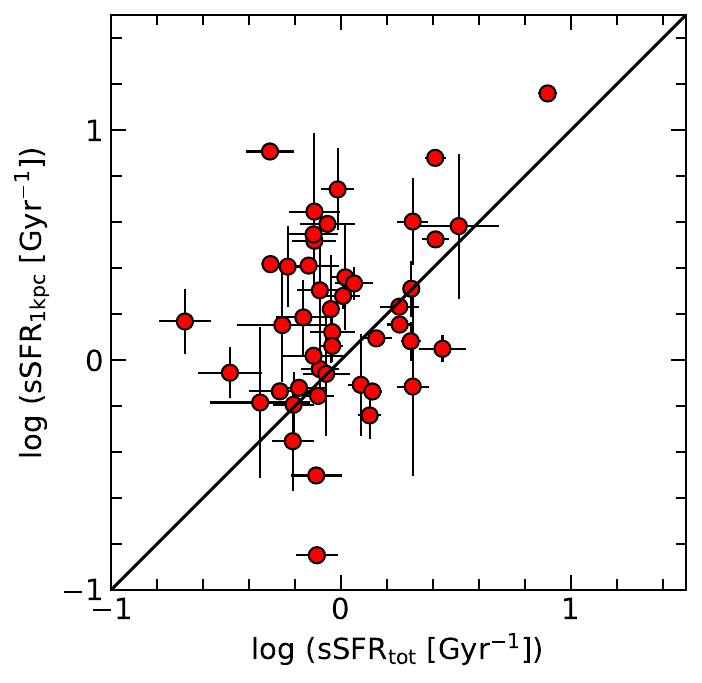}
\end{center}
	\caption{(Left) Rest-frame \textit{UVJ} diagram based on the best-fit SEDs for total (red circles) and central 1~kpc (orange squares) photometry obtained with CIGALE.  The solid line represents the separation between star-forming and quiescent populations from \citet{2011ApJ...735...86W}. 	The central regions have redder colors than the galaxy-wide values, approximately along the direction of $\Delta A_V=$ 1~mag. 
    (Middle) Comparison of dust attenuation at $V$-band from CIGALE between the overall and central 1~kpc regions.  The solid line represents the one-to-one relation.  
    (Right) Comparison of galaxy-wide and central sSFRs.  The solid line is the one-to-one relation.
	Alt text: Three panels. The left panel is a U minus V versus V minus J color diagram in which the central regions appear redder than the whole galaxies; the middle and right panels compare central and galaxy-wide dust attenuation and specific star formation rate.}
\label{fig:comparison_total_center}
\end{figure*}

The left panel of Figure~\ref{fig:comparison_total_center} shows the rest-frame \textit{UVJ} color--color diagram for the total and central 1~kpc best-fit SEDs of all 46 galaxies.  The central regions are systematically redder than the galaxy-wide values, primarily along the direction corresponding to $\Delta A_V =1$~mag, while remaining outside the quiescent region defined by \citet{2011ApJ...735...86W}.  

In the middle panel, we compare the dust attenuation values derived with CIGALE for the total and central photometry.  The dust attenuation within the central 1~kpc is systematically larger than that inferred from the integrated photometry.  This trend is consistent with the shift seen in the \textit{UVJ} diagram and suggests stronger dust attenuation as a major contributor to the central-to-global color differences, although stellar population age gradients may also play a role.  Together with the compact and centrally concentrated dust continuum emission discussed in Section~\ref{sec:bulge_dust_comparison}, these results provide independent evidence that the central regions of the massive star-forming galaxies in our sample commonly host substantial dust-obscured star formation.  Such enhanced central attenuation in massive star-forming galaxies at $z>1$ has also been reported from \textit{HST} and ground-based observations \citep[e.g.,][]{2016ApJ...817L...9N,2018ApJ...859...56T,2019PASJ...71...69S} and, more recently, from \textit{JWST} \citep[e.g.,][]{2022ApJ...941L..37M,2024A&A...688A..53L,2025ApJ...978..165H}.

The right panel of Figure~\ref{fig:comparison_total_center} compares the sSFRs inferred for the central 1~kpc regions ($\mathrm{sSFR_{1kpc}}$) with the galaxy-wide values ($\mathrm{sSFR_{tot}}$). The distribution is slightly skewed toward higher central sSFRs, with a majority of galaxies (33 of 46; 72\%) lying above the one-to-one relation. However, the large scatter indicates substantial galaxy-to-galaxy variation in the relative star-formation activity of the central regions. This diversity is broadly consistent with previous studies at cosmic noon, which have reported both suppressed central star formation \citep{2016ApJ...817L...9N,2018ApJ...859...56T} and enhanced central star formation activity \citep{2022ApJ...933...11I,2023ApJ...945..117A,2023ApJ...957L..15T}.

These central-global comparisons are subject to several caveats.
We note that no IR photometry is included in the SED fitting analysis of the central 1~kpc regions, whereas the galaxy-wide SED fitting includes far-infrared and ALMA photometry and uses a slightly different parameter grid (Section \ref{sec:sedfit_center}).  Consequently, heavily dust-obscured star formation may not be fully recovered from the optical-NIR photometry alone, and thus the central SFRs may be underestimated.  The inferred dust attenuation ($A_V$) is also subject to uncertainties arising from degeneracies with stellar population age and star-formation history.  Nevertheless, the centrally concentrated dust continuum emission detected by ALMA provides an independent indication that the central regions are more heavily obscured.

\subsection{Central star formation and bulge prominence}
\label{sec:central_bt}

\begin{figure*}
    \begin{center}
    \includegraphics[width=0.4\textwidth]{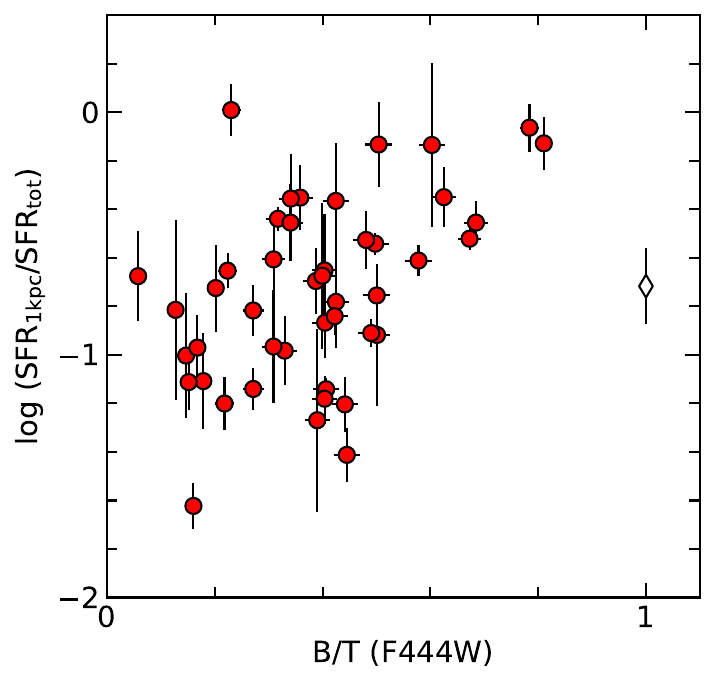}
    \includegraphics[width=0.4\textwidth]{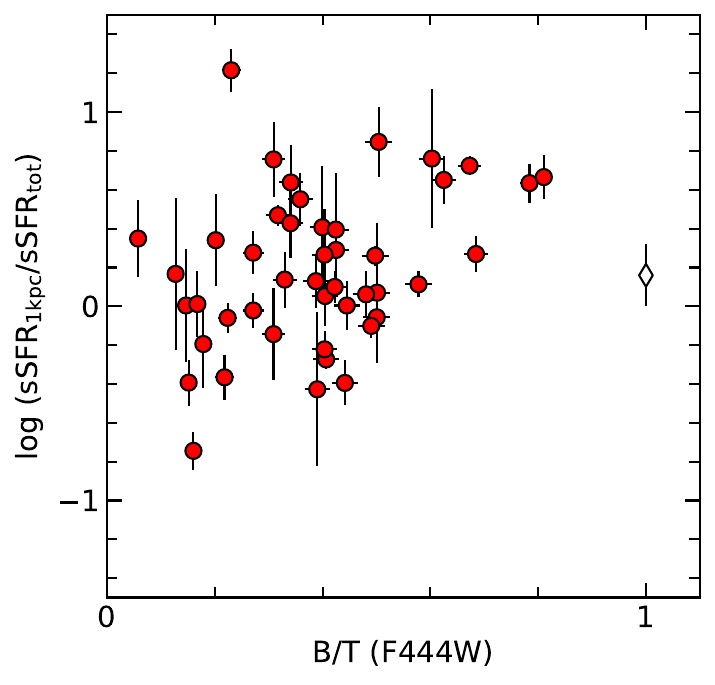}
    \end{center}
\caption{Ratios of the central to galaxy-wide SFR, $\mathrm{SFR_{1kpc}}/\mathrm{SFR_{tot}}$ (left), and sSFR, $\mathrm{sSFR_{1kpc}}/\mathrm{sSFR_{tot}}$ (right), as a function of the bulge-to-total F444W flux ratio ($\mathrm{B/T}$).  The bulge-dominated galaxy is shown as an open diamond.
	Alt text: Two scatter plots of the central to galaxy-wide ratios of star formation rate and of specific star formation rate versus the bulge-to-total ratio; the first shows a clear positive trend and the second a weaker positive trend.}
\label{fig:BT_vs_SFRratio}
\end{figure*}

We further examine how the spatial distribution of ongoing star formation relates to galaxy structure. Figure~\ref{fig:BT_vs_SFRratio} shows the ratios of the central to galaxy-wide SFR and sSFR as a function of $\mathrm{B/T}$ (left and right panels, respectively).  The central-to-total SFR ratio, $\mathrm{SFR_{1kpc}}/\mathrm{SFR_{tot}}$, correlates positively with $\mathrm{B/T}$ ($\rho_{\rm S}=0.417$, $p=0.004$); however, this trend is partly expected because a larger fraction of the stellar mass lies within 1~kpc in galaxies with higher $\mathrm{B/T}$.  After normalizing by stellar mass, the correlation becomes weaker but remains positive ($\rho_{\rm S}=0.300$, $p=0.045$), suggesting that galaxies with more prominent bulges tend to have relatively elevated specific star formation in their central regions.  Although this correlation is weak, it is unlikely to be an artifact of the missing infrared constraints on the central SFRs: if the central regions of high-$\mathrm{B/T}$ galaxies are more heavily obscured, including spatially resolved mid- to far-infrared constraints (e.g., from \textit{JWST}/MIRI or higher-resolution ALMA observations) would likely strengthen rather than weaken the trend.

This trend contrasts with the inside-out quenching picture, in which the growth of a dense central component is followed by the suppression of star formation from the center outward, as reported for massive star-forming galaxies at $z\sim1$--2 \citep{2016ApJ...817L...9N,2018ApJ...859...56T}.  In our sample, central star formation is not suppressed in galaxies with prominent bulges; if anything, it proceeds at a relatively higher specific rate, in line with studies that reported enhanced central star formation at cosmic noon \citep{2022ApJ...933...11I,2023ApJ...957L..15T}.  One possible reason for this difference is that the earlier measurements were largely based on rest-frame UV or H$\alpha$ emission, which can miss heavily obscured star formation, whereas the central regions of our galaxies are strongly attenuated and coincide with compact dust continuum emission (Section~\ref{sec:bulge_dust_comparison}).

Together with the absence of a correlation between $\mathrm{B/T}$ and the galaxy-wide sSFR (Figure~\ref{fig:btratio_gas}, left), this indicates that, at least in our sample, the presence of a bulge suppresses star formation neither in the disk nor in the bulge itself.  This is not in tension with morphological quenching, which is expected to operate in spheroid-dominated systems and to become less effective in gas-rich disks \citep{2009ApJ...707..250M}; even in the local Universe, galaxies with $\mathrm{B/T}$ comparable to ours, such as the Milky Way, host actively star-forming disks.  Instead, our results, together with the more compact dust emission at higher $\mathrm{B/T}$ (Section~\ref{sec:bulge_dust_comparison}), are consistent with bulges still growing in situ through centrally concentrated, dust-obscured star formation, as expected in gas-rich compaction scenarios \citep[e.g.,][]{2013ApJ...765..104B,2015ApJ...813...23V,2017ApJ...840...47B}, and with the statistical finding that most bulge-dominated galaxies at $z\gtrsim1.5$ are star forming \citep{2026A&A...707A.391S}.

\begin{figure}
    \begin{center}
    \includegraphics[width=0.9\columnwidth]{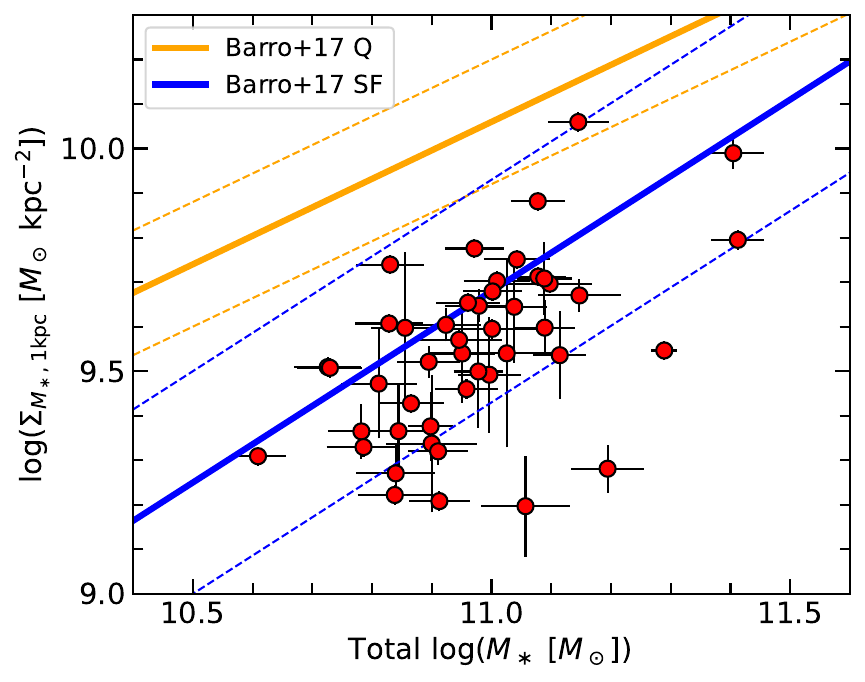}
    \end{center}
\caption{Central stellar mass density within 1 kpc ($\Sigma_{\ast,\rm 1kpc}$) as a function of total stellar mass. Solid lines indicate the relations for star-forming (blue) and quiescent (orange) galaxies at $1.4<z<2.2$ from \citet{2017ApJ...840...47B}, while dashed lines represent the corresponding $1\sigma$ scatters of 0.25~dex and 0.14~dex, respectively.
	Alt text: Scatter plot of the stellar mass surface density within the central one kiloparsec versus total stellar mass, with reference relations for star-forming and quiescent galaxies; all galaxies lie below the quiescent relation.}
\label{fig:central_density}
\end{figure}

This interpretation is further supported by the central stellar mass densities, $\Sigma_{\ast,\rm 1kpc}$, derived from the central stellar masses $M_{\ast,\rm 1kpc}$.  As shown in Figure~\ref{fig:central_density}, those of our galaxies are consistent with the relation for star-forming galaxies and all lie below that for quiescent galaxies at similar redshifts \citep{2017ApJ...840...47B}, indicating that their cores have not yet reached the densities typical of quenched systems.  This does not contradict the quiescent-like sizes of the bulge components (Section~\ref{sec:btratio}), because the bulges contain only a fraction of the total stellar mass.  We note that the central stellar masses are measured from PSF-matched rather than PSF-deconvolved images, so that $\Sigma_{\ast,\rm 1kpc}$ may be underestimated for the most compact bulges.

\subsection{Gas content and star-formation mode in the central 1~kpc}
\label{sec:mgas_SFR}

To further investigate the physical conditions of star formation in the central regions, we estimate the molecular gas mass within the central 1~kpc using the best-fit profile of the dust continuum emission (Section~\ref{sec:alma-obs}).  We focus only on the bulge-dust aligned subsample (Section~\ref{sec:bulge_dust_comparison}), for which the dust emission and the central aperture used for the SED fitting, centered on the F444W peak, trace the same region.  

We note that the angular scale corresponding to 1~kpc ($\sim 0.118\arcsec$) is substantially smaller than the ALMA synthesized beam ($0.56\arcsec \times 0.44\arcsec$).  Therefore, the 897~$\mu$m flux within the central 1~kpc cannot be directly resolved by our observations.  Instead, we estimate the central flux fraction using the best-fit dust continuum profile obtained from the \textit{uv}-plane fitting, convolved with the F444W PSF to match the effective resolution of the central photometry (Section~\ref{sec:sedfit_center}), and derive the corresponding molecular gas mass ($M_{\rm gas,1kpc}$) by assuming the same galaxy-integrated ratio of $M_{\rm gas,tot}/S_{\rm 897\mu m}$.  This approach further assumes that there is no radial variation in the dust SED shape that would affect the conversion from $S_{\rm 897\mu m}$ to $M_{\rm dust}$, and that the gas-to-dust mass ratio is constant across each galaxy.  The latter corresponds to neglecting metallicity gradients, which is broadly consistent with the weak metallicity gradients reported from NIR IFU observations at similar redshifts \citep[e.g.,][]{2016ApJ...827...74W}.  The resulting central gas masses should therefore be regarded as model-dependent estimates rather than direct measurements.

\begin{figure}
    \begin{center}
    \includegraphics[width=0.9\columnwidth]{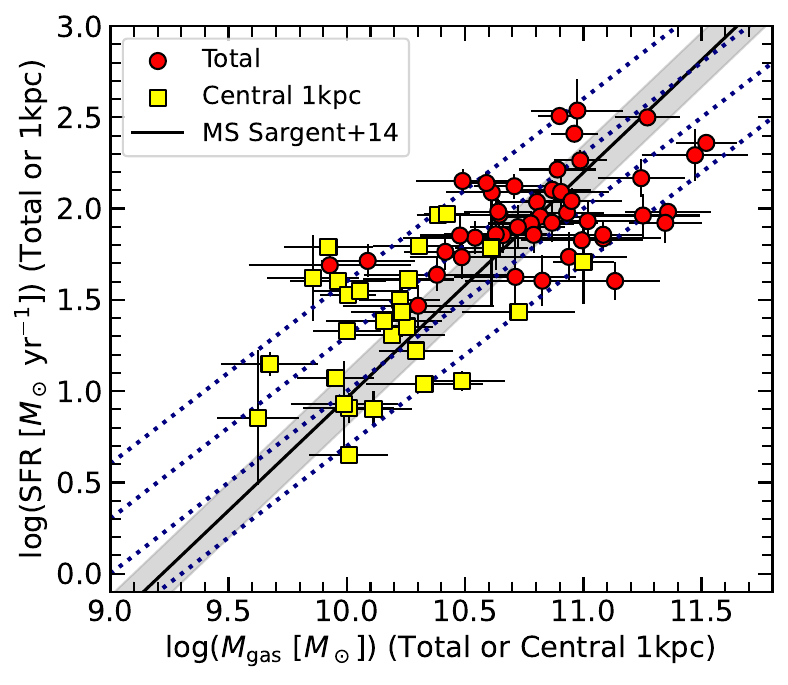}
    \includegraphics[width=0.9\columnwidth]{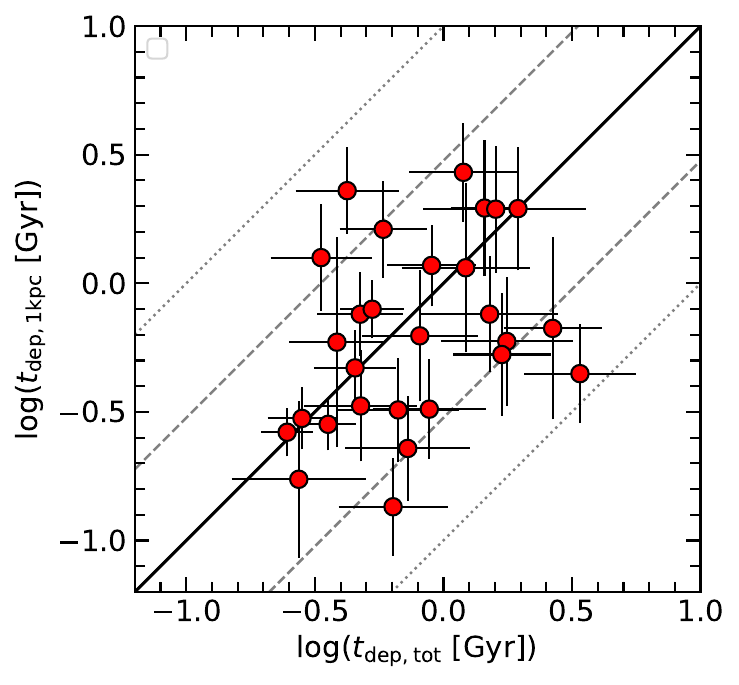}
    \end{center}
	\caption{Upper panel: Relation between gas mass and SFR for the entire galaxies (red circles) and the central 1~kpc regions (yellow squares).  Central measurements are shown only for the bulge--dust aligned subsample 	(Section~\ref{sec:bulge_dust_comparison}).  The solid line shows the approximately redshift-independent molecular gas mass--SFR relation for main-sequence galaxies from \citet{2014ApJ...793...19S}.  The dotted lines indicate constant  depletion timescales of 0.25, 0.5, 1.0, and 2.0~Gyr. 
    Lower panel: Comparison between the galaxy-integrated depletion timescale and the depletion timescale inferred for the central 1~kpc region.  The solid line indicates the one-to-one relation, while the dashed and dotted lines correspond to ratios of 3 and 1/3, and 10 and 1/10, respectively.
	Alt text: Two scatter plots. The upper panel shows star formation rate versus gas mass for whole galaxies and central regions; the lower panel compares central and galaxy-wide depletion times.}
	\label{fig:Mgas_SFR}
\end{figure}

In the upper panel of Figure~\ref{fig:Mgas_SFR}, we compare the SFR and molecular gas mass between the total galaxy and the inferred central 1~kpc regions.  Both the integrated and central estimates broadly follow the empirical relation for main-sequence galaxies from \citet{2014ApJ...793...19S}, shown by the solid line.  
Because this relation is calibrated for galaxy-integrated quantities, the comparison with the central 1~kpc measurements is intended as a reference rather than a directly calibrated resolved relation.

The inferred gas depletion timescales of the central regions span a wide range from $\sim 0.1$ to 2.7~Gyr, comparable to the range seen in the integrated measurements.  In the lower panel of Figure~\ref{fig:Mgas_SFR}, we compare the depletion timescales measured for the total galaxy and the inferred central 1~kpc regions ($t_{\rm dep,tot}$ and $t_{\rm dep,1kpc}$, respectively).  The two quantities show only a weak correlation ($\rho_{\rm S}=0.37$, $p=0.055$), with substantial scatter around the one-to-one relation.  While some galaxies exhibit similar depletion timescales on global and central scales, others differ by nearly an order of magnitude.  

Previous studies based on high-resolution CO observations have reported enhanced star-formation efficiency in the central regions of massive star-forming galaxies at $z=1$--3 relative to their outskirts \citep{2019ApJ...883...81S,2022ApJ...933...11I,2023ApJ...957L..15T}.  Our model-dependent estimates are broadly consistent with the idea that some galaxies host efficient central star formation.  However, the large scatter in the inferred central depletion timescales, together with the weak correlation between the central and galaxy-wide depletion timescales, indicates substantial galaxy-to-galaxy variation in the efficiency of central star formation.  This is also consistent with the large scatter seen in the central-to-total sSFR comparison in Section \ref{sec:results_1kpc}.  This may indicate that, at least for a substantial fraction of the sample, star formation associated with bulge growth proceeds in a relatively moderate mode rather than in an extreme starburst mode.

\begin{figure}
    \begin{center}
    \includegraphics[width=0.8\columnwidth]{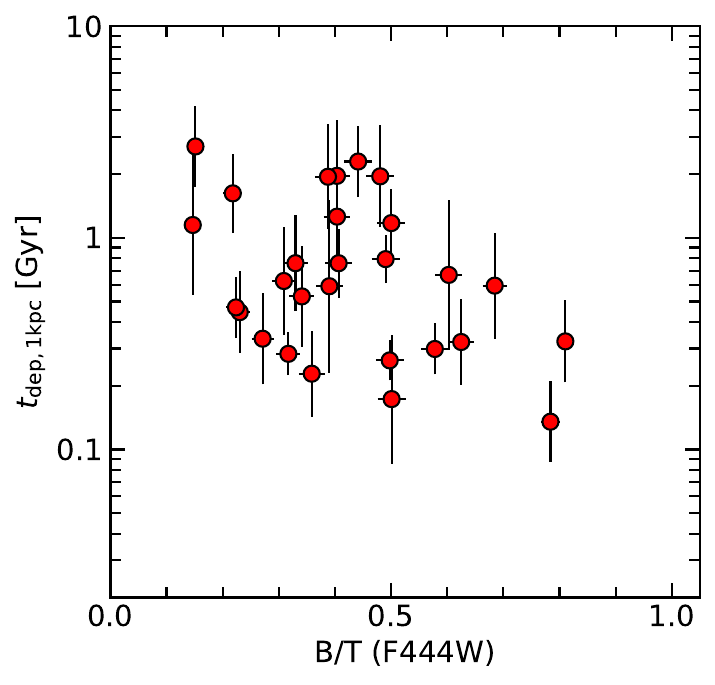}
    \end{center}
\caption{Gas depletion timescale within the central 1~kpc, $t_{\rm dep,1kpc}$, as a function of $\mathrm{B/T}$ for the bulge--dust aligned subsample (Section~\ref{sec:bulge_dust_comparison}).
	Alt text: Scatter plot of the gas depletion time within the central one kiloparsec versus the bulge-to-total ratio for 28 galaxies, showing a weak, not statistically significant, tendency toward shorter depletion times at higher ratios.}
\label{fig:BT_tdep1kpc}
\end{figure}

We further examine whether the efficiency of central star formation depends on the prominence of the bulge.  Figure~\ref{fig:BT_tdep1kpc} shows $t_{\rm dep,1kpc}$ as a function of $\mathrm{B/T}$.  The central depletion time shows a weak negative trend with $\mathrm{B/T}$ ($\rho_{\rm S}=-0.31$, $p=0.11$), which is not statistically significant.  Thus, our data provide no evidence that central star formation proceeds less efficiently in galaxies with more prominent bulges, as would be expected if a dominant bulge stabilized the central gas against fragmentation \citep{2009ApJ...707..250M}.  If anything, the central gas tends to be consumed slightly faster in galaxies with higher $\mathrm{B/T}$, in line with their elevated central sSFRs (Section~\ref{sec:central_bt}).

\subsection{Implications and limitations}
\label{sec:implications}

Our results provide insights into the relationship between bulge assembly and star formation in massive galaxies at $z\sim1.5$.  Among galaxies of similar stellar mass, $\mathrm{B/T}$ varies widely, yet it shows no significant correlation with the galaxy-integrated sSFR, gas fraction, or depletion time.  Within the star-forming population examined here, a prominent bulge can therefore coexist with a substantial gas reservoir and efficient star formation, and the assembly of a central stellar structure does not necessarily coincide with the global suppression of star formation.

On smaller scales, our results suggest that the bulges are still being built by centrally concentrated, dust-obscured star formation.  The dust continuum emission is generally as compact as the bulge, and dust emission more extended than the bulge is found only at low $\mathrm{B/T}$, as expected if dusty star formation becomes increasingly concentrated as the bulge grows, while the disk may continue to grow inside out \citep[e.g.,][]{2016ApJ...828...27N}.  The central regions are redder but not quiescent, their sSFRs relative to the galaxy-wide values increase with $\mathrm{B/T}$, and their stellar mass densities remain below those of quiescent galaxies; inside-out quenching has thus not yet begun in these galaxies.  Nor do we find longer central depletion times at higher $\mathrm{B/T}$, as would be expected from morphological quenching, and the wide range of central depletion times indicates that this central star formation does not universally proceed in an extreme starburst mode.

However, our results do not establish a unique evolutionary sequence, nor do they determine whether bulge growth will eventually play a causal role in quenching.  Statistically, star-forming bulge-dominated galaxies appear to be the progenitors of quiescent bulges \citep{2026A&A...707A.391S}, but other processes, including changes in gas supply and feedback associated with black hole growth, may also contribute to the eventual suppression of star formation.

Several limitations should be noted.  Our sample consists of H$\alpha$-detected galaxies with a modest bias toward the upper part of the main sequence (Section~\ref{sec:sample}), and excludes X-ray-detected AGNs and quiescent galaxies, limiting our ability to investigate the transition to quiescence.  The F444W decomposition provides flux-weighted structural parameters, and the central 1~kpc aperture, comparable in size to the F444W PSF, neither corresponds to the entire bulge nor excludes light from larger radii.  The central SFRs lack spatially resolved infrared constraints, and the central gas masses rely on extrapolating the dust profiles below the ALMA beam scale with spatially constant conversion factors, so that the central depletion times are model dependent.  Future observations resolving both the obscured star formation and the molecular gas will be essential for establishing how bulge assembly is connected to the subsequent evolution of star formation.

\section{Summary}
\label{sec:summary}

In this paper, we investigate the build-up of central stellar structures in massive star-forming galaxies at $z\sim1.5$ using \textit{JWST}/NIRCam imaging and ALMA Band-7 observations. Our sample is drawn from H$\alpha$-detected galaxies in the FMOS-COSMOS survey, for which ALMA provides molecular gas properties and dust continuum sizes. Combining the rest-frame near-infrared stellar structures with the molecular gas and dust continuum measurements, we examine how bulge growth is related to the global gas properties and to star formation in the central regions.  Our main findings are as follows:

\begin{itemize}
    \item Profile fitting with bulge$+$disk models reproduces the observed F444W light profiles better than a single-component model for all galaxies, one of which is regarded as bulge-dominated because its disk component is negligible.  The derived $\mathrm{B/T}$ ratios range from $\sim 0.1$ to 0.8, indicating a wide variety of bulge prominence among massive star-forming galaxies at $z\sim 1.5$.

    \item We find no statistically significant correlation between $\mathrm{B/T}$ and galaxy-wide sSFR, gas fraction ($\mu_{\rm gas}$), or gas depletion time ($t_{\rm dep,tot}$).  These results suggest that, among massive star-forming galaxies around the main sequence, the presence of a prominent bulge does not necessarily coincide with reduced global gas content or star-formation efficiency.

    \item The dust continuum emission is generally compact compared to the stellar disk and has sizes broadly comparable to those of the stellar bulge, although the dust-to-bulge size ratio shows substantial scatter.  Galaxies with dust emission clearly more extended than the stellar bulge are found only at relatively low $\mathrm{B/T}$ ratios ($\lesssim0.4$), whereas galaxies with high $\mathrm{B/T}$ ratios tend to have dust emission comparable to or more compact than the stellar bulge.  The observed distribution in the B/T versus dust-to-bulge size ratio plane may be consistent with an outside-in picture of bulge growth, in which centrally concentrated dusty star formation precedes the development of a prominent stellar bulge within an extended stellar disk.

    \item SED fitting of the central 1~kpc regions shows systematically redder colors than the galaxy-integrated measurements.  These color differences are likely to be primarily due to stronger dust attenuation at the center.  The central regions are not located in the quiescent region of the rest-frame UVJ diagram.  Together with the compact ALMA dust emission, these measurements support the presence of ongoing obscured star formation in the central regions.

    \item Galaxies with higher $\mathrm{B/T}$ tend to have higher central-to-galaxy-wide sSFR ratios, although the correlation is weak, and the central stellar mass densities of our galaxies are consistent with those of star-forming galaxies and below those of quiescent galaxies.  These results suggest that the bulges are still growing in situ through centrally concentrated star formation, which is likely heavily obscured by dust, rather than being quenched from the inside out.

    \item The inferred gas depletion timescales within the central 1~kpc span a wide range and show only a weak correlation with the galaxy-integrated depletion timescales.  Together with the large scatter in the comparison between central and global sSFRs, this indicates substantial galaxy-to-galaxy variation in the efficiency of central star formation.  Although some galaxies exhibit short central depletion timescales comparable to those of starburst systems, many others have depletion timescales similar to those expected for main-sequence galaxies.  We find no evidence for longer central depletion times in galaxies with higher $\mathrm{B/T}$.

\end{itemize}

In order to further characterize the physical conditions of the dusty central regions in massive star-forming galaxies, submillimeter observations at angular resolutions comparable to those of \textit{JWST}/NIRCam will be required.  Such observations would enable direct measurements of the spatial distribution of dust and molecular gas on sub-kiloparsec scales.  Combined with spatially resolved SED fitting from the optical to submillimeter regimes, these observations will provide a more complete view of how bulges assemble and how star formation proceeds in the central regions of massive galaxies at cosmic noon.

\section*{Funding}
This work was supported by JSPS KAKENHI Grant Number JP25K07362.

\begin{ack}
This paper makes use of the following ALMA data: ADS/JAO.ALMA\#2021.1.01133.S and ADS/JAO.ALMA\#2015.1.00568.S. 
ALMA is a partnership of ESO (representing its member states), NSF (USA) and NINS (Japan), together with NRC (Canada), MOST and ASIAA (Taiwan), and KASI (Republic of Korea), in cooperation with the Republic of Chile. 
The Joint ALMA Observatory is operated by ESO, AUI/NRAO and NAOJ.  
This work is based on observations made with the NASA/ESA/CSA \textit{James Webb Space Telescope} and the NASA/ESA \textit{Hubble Space Telescope}. The data were obtained from the Mikulski Archive for Space Telescopes at the Space Telescope Science Institute, which is operated by the Association of Universities for Research in Astronomy, Inc., under NASA contract NAS 5-03127 for \textit{JWST} and NAS 5-26555 for \textit{HST}. The \textit{JWST} observations are associated with program \#1727.
This work is also based in part on data collected at the Subaru Telescope, which is operated by the National Astronomical Observatory of Japan.
Kavli IPMU is supported by the World Premier International Research Center Initiative (WPI), MEXT, Japan.
The authors used ChatGPT (OpenAI; GPT-5 and GPT-6 series models) and Claude Opus 5.5 (Anthropic) to assist with drafting and revising the text of this manuscript. These tools were not used for data reduction, analysis, or the interpretation of the results. All AI-assisted text was critically reviewed, verified, and revised by the authors, who take full responsibility for the content of this publication.
\end{ack}

\section*{Data availability}
The ALMA data are available from the ALMA Science Archive. The \textit{JWST} and \textit{HST} data are available from the Mikulski Archive for Space Telescopes (MAST). The FMOS-COSMOS catalog is publicly available \citep{2019ApJS..241...10K}. Other data underlying this article will be shared on reasonable request to the corresponding author.

\appendix
\section*{Appendix 1. ALMA 897~$\mu$m continuum profile-fitting results}
\label{appendix_alma}

Table~\ref{tab:alma_1kpc} presents the results of the profile fitting to the ALMA 897~$\mu$m continuum visibilities on the $uv$ plane for the 35 sources with $\mathrm{S/N}(S_{\rm 897\mu m}) \ge 5$ (see Section \ref{sec:bulge_dust_comparison}). The listed quantities are the total 897~$\mu$m flux density, the effective radius of the dust continuum emission, the fraction of the best-fit continuum flux enclosed within the central 1~kpc radius after convolution with the F444W PSF, and a flag indicating whether the ALMA centroid is spatially consistent with the F444W center within 1~kpc (see Section \ref{sec:bulge_dust_comparison}).

\begin{table*}
\tbl{Summary of the profile fitting to the ALMA 897~$\mu$m continuum visibilities on the $uv$-plane}{
\begin{tabular}{ccccc}
\hline 
INDEX & $S_{\rm 897\mu m}$ & $R_{\rm e,dust}$ & $f_{\rm 1kpc, 897\mu m}$ & Bulge-dust aligned \\
& mJy & kpc & & (T or F) \\ 
\hline 
81 & $0.953 \pm 0.142$ & $1.966 \pm 0.187$ & 0.134 & T \\
147 & $1.283 \pm 0.113$ & $1.226 \pm 0.098$ & 0.229 & T \\
193 & $0.910 \pm 0.136$ & $1.860 \pm 0.185$ & 0.144 & F \\
275 & $1.175 \pm 0.185$ & $2.824 \pm 0.221$ & 0.082 & T \\
281 & $1.025 \pm 0.138$ & $1.904 \pm 0.168$ & 0.140 & T \\
285 & $0.885 \pm 0.119$ & $1.501 \pm 0.159$ & 0.183 & T \\
316 & $2.585 \pm 0.092$ & $0.871 \pm 0.041$ & 0.307 & T \\
326 & $1.166 \pm 0.123$ & $1.580 \pm 0.126$ & 0.175 & T \\
428 & $1.414 \pm 0.153$ & $2.200 \pm 0.140$ & 0.115 & T \\
495 & $0.984 \pm 0.144$ & $2.004 \pm 0.184$ & 0.130 & F \\
531 & $1.881 \pm 0.214$ & $2.976 \pm 0.163$ & 0.076 & T \\
802 & $2.487 \pm 0.106$ & $0.947 \pm 0.049$ & 0.289 & T \\
852 & $2.919 \pm 0.269$ & $3.849 \pm 0.146$ & 0.052 & T \\
1147 & $1.286 \pm 0.109$ & $1.013 \pm 0.098$ & 0.274 & T \\
1165 & $0.826 \pm 0.108$ & $0.984 \pm 0.150$ & 0.278 & F \\
1236 & $1.078 \pm 0.183$ & $2.369 \pm 0.223$ & 0.107 & T \\
1244 & $1.762 \pm 0.139$ & $1.590 \pm 0.094$ & 0.174 & T \\
1394 & $2.094 \pm 0.266$ & $3.728 \pm 0.199$ & 0.055 & F \\
1590 & $0.715 \pm 0.116$ & $1.124 \pm 0.185$ & 0.248 & T \\
1663 & $1.563 \pm 0.197$ & $2.602 \pm 0.170$ & 0.094 & T \\
1749 & $1.294 \pm 0.171$ & $2.174 \pm 0.170$ & 0.118 & T \\
1766 & $2.164 \pm 0.133$ & $1.488 \pm 0.073$ & 0.185 & T \\
1781 & $1.306 \pm 0.157$ & $1.914 \pm 0.148$ & 0.138 & T \\
1798 & $2.964 \pm 0.170$ & $2.149 \pm 0.073$ & 0.119 & F \\
1831 & $1.775 \pm 0.135$ & $1.513 \pm 0.089$ & 0.184 & T \\
1871 & $4.302 \pm 0.106$ & $0.923 \pm 0.028$ & 0.303 & T \\
1945 & $0.959 \pm 0.114$ & $1.079 \pm 0.135$ & 0.127 & F \\
1987 & $2.224 \pm 0.122$ & $0.914 \pm 0.055$ & 0.298 & T \\
2028 & $1.010 \pm 0.118$ & $1.137 \pm 0.132$ & 0.245 & T \\
2074 & $0.755 \pm 0.122$ & $0.896 \pm 0.184$ & 0.298 & F \\
2151 & $1.029 \pm 0.132$ & $1.074 \pm 0.144$ & 0.259 & T \\
2423 & $0.818 \pm 0.147$ & $1.307 \pm 0.204$ & 0.215 & T \\
2537 & $1.349 \pm 0.169$ & $1.465 \pm 0.138$ & 0.191 & T \\
2905 & $0.683 \pm 0.116$ & $0.763 \pm 0.199$ & 0.339 & T \\
4426 & $1.211 \pm 0.141$ & $1.223 \pm 0.132$ & 0.230 & T \\
\hline
\end{tabular}}
\label{tab:alma_1kpc}
\end{table*}

\begin{figure}
\begin{center}
    \includegraphics[height=0.4\textwidth]{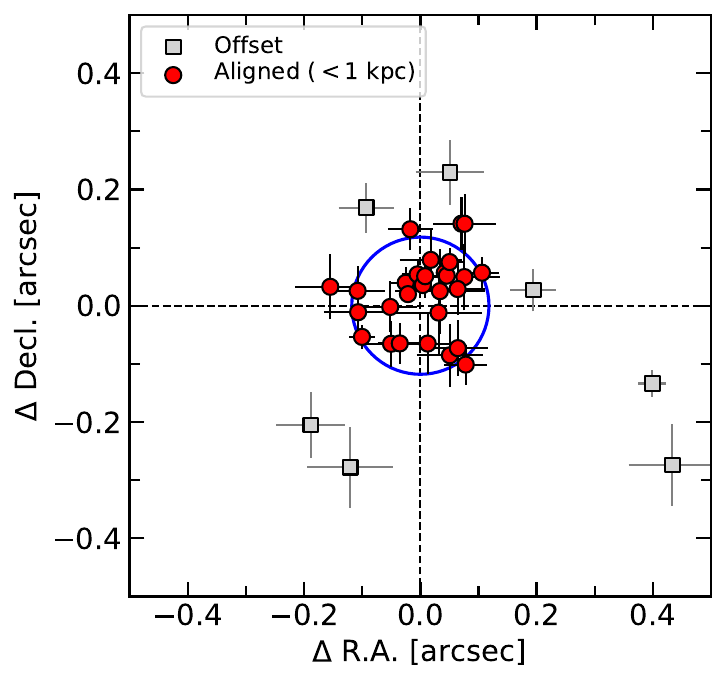}
\end{center}
	\caption{Spatial offset in RA and Dec between the peak position at 4.4~$\mu$m and the best-fit central position at 897~$\mu$m.  Red circles show the bulge--dust aligned subsample, and gray squares show the sources with significant spatial offsets, for which the dust emission is unlikely to be spatially aligned with the bulge component.  The blue circle indicates a radius of 0.118\arcsec\ ($\approx1$~kpc at $z=1.5$).
	Alt text: Scatter plot of the offsets in right ascension and declination between the near-infrared peak and the center of the dust emission, with a reference circle of radius 0.118 arcseconds.}
	\label{fig:offsets}
\end{figure}

Figure~\ref{fig:offsets} shows the spatial offsets between the F444W peak positions and the best-fit centers of the dust continuum emission for the 35 sources used in the size analysis. For 28 sources, the two positions are consistent within 1~kpc after accounting for the positional uncertainties; these sources define the bulge--dust aligned subsample used in Section~\ref{sec:bulge_dust_comparison}.

Among the sources excluded from this subsample, INDEX 1798 shows multiple stellar components and a disturbed morphology (Figure~\ref{fig:rgbmap}). The dust continuum emission is located between the two main stellar components, suggesting that the spatial offset is associated with an ongoing merger.

\section*{Appendix 2.  Two-component fitting results for the F444W images}
\label{appendix_galight}

\begin{figure*}
    \begin{center}
    \includegraphics[width=0.8\textwidth]{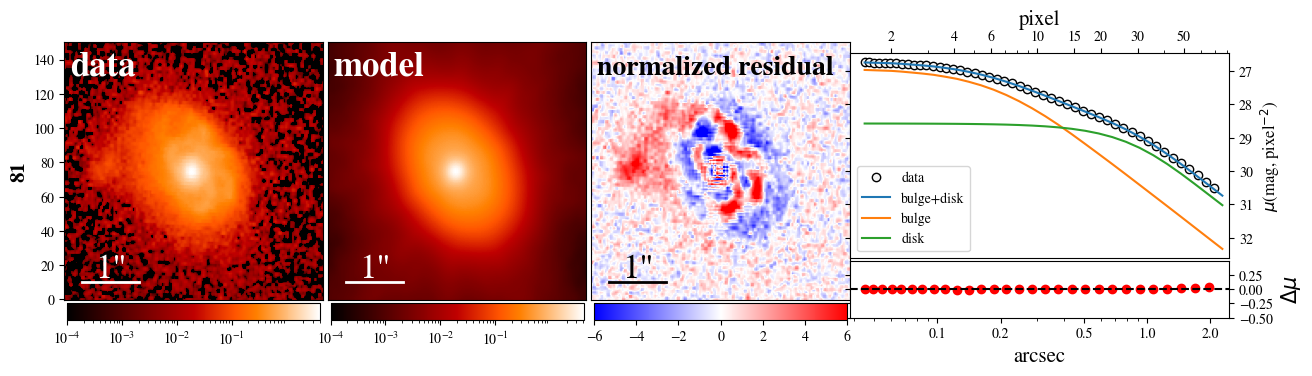} \\
    \includegraphics[width=0.8\textwidth]{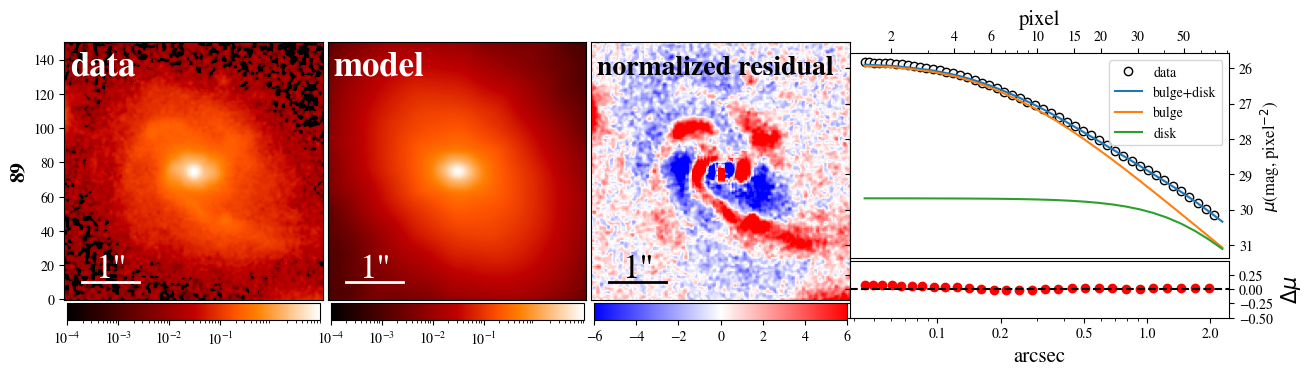} \\
    \includegraphics[width=0.8\textwidth]{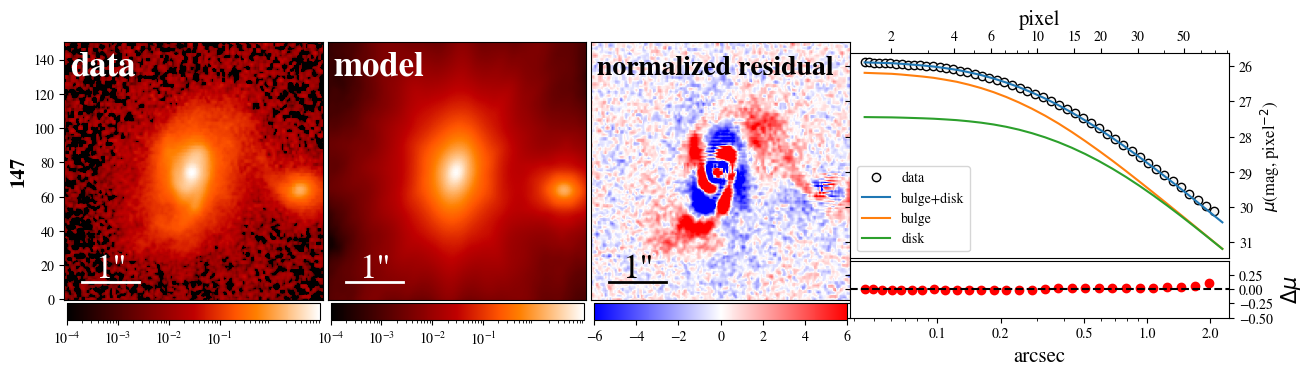} \\
    \includegraphics[width=0.8\textwidth]{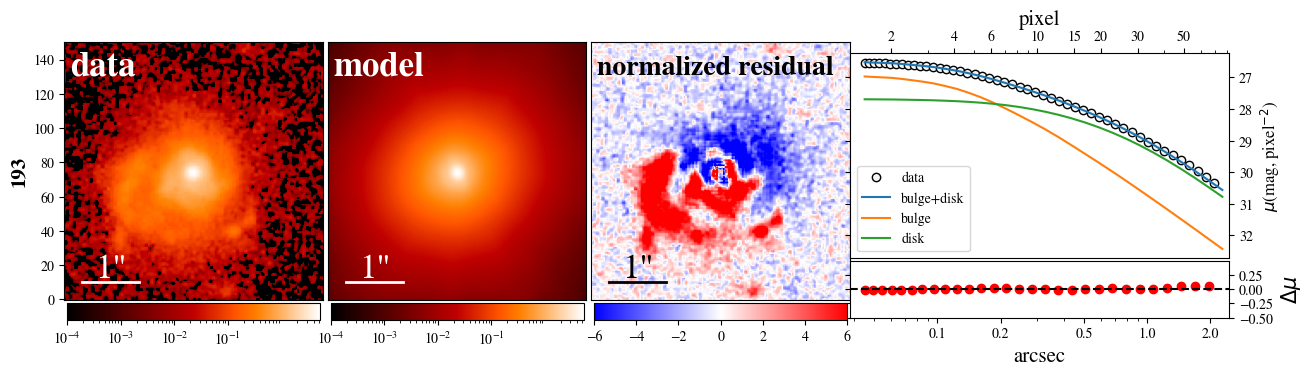} \\
    \includegraphics[width=0.8\textwidth]{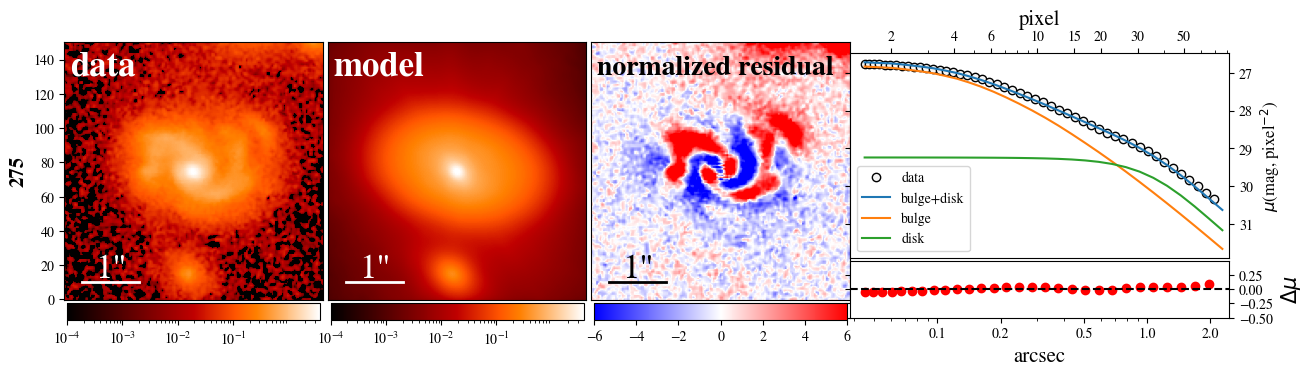}
    \end{center}
	\caption{Two component fitting results from GALIGHT (Section~\ref{sec:galight}). 
	From left to right, each panel shows the F444W image, the best-fit model image, the residual map, 
	and the radial profiles (data, bulge$+$disk, bulge, and disk) together with the residual profile. 
	The fitting results for all the sources are available online.
	Alt text: Five rows of panels for five example galaxies, each row showing the observed image, the model image, the residual image, and radial surface brightness profiles of the data and the model components.}
	\label{fig:galight_output}
\end{figure*}

Figure~\ref{fig:galight_output} shows examples of the final GALIGHT output plots for the two-component fits to the F444W images of the massive FMOS-COSMOS galaxies described in Section~\ref{sec:galight}. The fitting results for all sources are available online.

\bibliographystyle{plainnat3}
\bibliography{refs}

\end{document}